\documentclass[aps,prc,twocolumn,showpacs,superscriptaddress,nofootinbib,nolongbibliography,floatfix]{revtex4-2}  
\usepackage{changes} 
\usepackage[para,online,flushleft]{threeparttable}
\usepackage{graphicx}  
\usepackage{dcolumn}   
\usepackage{bm}        
\usepackage{amssymb,amsmath,amsfonts} 
\usepackage[breaklinks=true,debug=true]{hyperref}
\usepackage{braket}    
\usepackage{booktabs}
\usepackage{multirow}
\usepackage{pgfplotstable}
\usepackage{adjustbox}
\usepackage{gnuplottex}
\usepackage[T1]{fontenc}
\usepackage[utf8]{inputenc}
\usepackage{color}
\usepackage{dsfont}
\usepackage{tikz}
\usepackage{pgfplots}
\usepgfplotslibrary{fillbetween}
\usetikzlibrary {arrows.meta}
\usepackage{float}
\usetikzlibrary{matrix}

\usepackage{enumitem} 

\usepgfplotslibrary{groupplots}
\pgfplotsset{compat=newest}
\usepgfplotslibrary{units}
\usetikzlibrary{patterns}

\tikzset{
    blocked/.style={
        draw,
        rectangle,
        minimum width=1cm,
        minimum height=0.8cm
    }
}

\begin{document}


\title{On the correlation between the isospin-symmetry breaking correction and $E0$ transition strength in superallowed $0^+\rightarrow0^+$ nuclear $\beta$ decay}

\author{L.~Xayavong} 
\affiliation{Department of Physics, Yonsei University, Seoul 03722, South Korea}
\author{Calvin W.\,Johnson}
\affiliation{Department of Physics San Diego State University 5500 Campanile Drive San Diego CA 92182-1233 United States}
\author{N.~A.~Smirnova} 
\affiliation{LP2IB (CNRS/IN2P3-Universit\'e de Bordeaux), 33170 Gradignan cedex, France}
\author{Y.~Lim}
\affiliation{Department of Physics, Yonsei University, Seoul 03722, South Korea}
\author{J.~Ha}
\affiliation{Center for Exotic Nuclear Studies, Institute for Basic Science, Daejeon 34126, South Korea}
\author{Y.~H. Song}
\affiliation{Institute for Rare Isotope Sciences, Institute for Basic Science, Daejeon, 34000, South Korea} 

\vskip 0.25cm  
\date{\today}

\begin{abstract}
\noindent\textbf{Background:} The isospin-symmetry breaking correction $\delta_C$ to superallowed $0^+\rightarrow0^+$ nuclear $\beta$ decay of isotriplets enters the extraction of the Cabibbo–Kobayashi–Maskawa matrix element $V_{ud}$ and must be known at the $\mathcal{O}(10^{-4})$ level. Shell-model values of $\delta_C$ are typically obtained in single-shell spaces, where $E0$ transitions between $0^+$ states vanish, although sizable $\rho^2(E0)$ values are measured in many $T_z=+1$ nuclei. 
These measured values show an apparent anticorrelation with shell-model $\delta_C$ values. Even a modest trend of this kind matters, because the nucleus-to-nucleus variation of $\delta_C$ is tied to the conserved-vector-current (CVC) hypothesis, while a common offset, which CVC tests cannot detect, would shift $V_{ud}$. 
\par\noindent\textbf{Purpose:} We examine whether this anticorrelation has a theoretical basis, and test the shell-model wave functions used for $\delta_C$ against the measured $\rho^2(E0)$, which has not been done before for these nuclei. More generally, we ask whether $\rho^2(E0)$ in the $T_z=+1$ member of an isotriplet can serve as an experimental diagnostic of $\delta_C$.  
\par\noindent\textbf{Methods:} We study the relation between $\delta_C$ and $\rho^2(E0)$ analytically, using a double commutator of the Fermi and $E0$ operators and a two-state isospin-mixing model, rooted in first-order perturbation theory. 
Shell-model calculations of $\rho^2(E0)$ are then performed for $T_z=+1$ nuclei in the same model spaces and with the same interactions as in previous calculations of $\delta_C$. 
Benchmark no-core shell-model calculations are also conducted for the $A=6$ isotriplet using the chiral N$^3$LO and Daejeon16 interactions in model spaces up to $N_\text{max}=12$. 
\par\noindent\textbf{Results:} The two-state model yields an anticorrelation between $\delta_C$ and $\rho^2(E0)$, which is most pronounced at small $\rho^2(E0)$. Among the available predictions of $\delta_C$, only the shell model exhibits this behavior, although only qualitatively. With conventional effective charges, the ZBM and ZBM2 spaces underestimate the measured $\rho^2(E0)$ values, most strongly in $^{20}$Ne and $^{24}$Mg. Doubling the effective charges improves the agreement for $^{16}$O, $^{18}$O and $^{42}$Ca with some interactions, but not $^{20}$Ne or $^{24}$Mg. In the no-core shell model, $\delta_C$ and $\rho^2(E0)$ for the $A=6$ isotriplet converge slowly, and no robust correlation is established for $N_\text{max}\leq12$. Nevertheless, an anticorrelation tends to emerge along the variational optima for the Daejeon16 interaction, especially for $N_\text{max}\geq8$. 
\par\noindent\textbf{Conclusions:} The observed anticorrelation suggests that the single-shell $\delta_C$ values for the $A=10,14,26,30,$ and $34$ multiplets, where single-shell calculations give vanishing $\rho^2(E0)$, are likely overestimated. The same may hold for the ZBM-space values near $A=22$ and for other cases where the calculated $\rho^2(E0)$ underestimates experiment, within the effective-charge and interaction uncertainties. These findings motivate further studies of $\rho^2(E0)$ as an independent probe of the nuclear wave functions behind $\delta_C$.  
\end{abstract}

\maketitle 

\section{Introduction}\label{intro}

Nuclear $\beta$ decay has long been a powerful tool for testing the Standard Model at the low-energy, high-precision frontier. At the microscopic level, such processes can be described as transitions between specific states with well-defined quantum numbers. As in free neutron decay, transitions in which the emitted leptons carry no orbital angular momentum ($\Delta L=0$) are classified as allowed. These can be further divided, according to the spin change, into Fermi ($\Delta S=0$) and Gamow-Teller ($\Delta S=1$) types, corresponding to the vector and axial-vector components of the standard hadronic $V-A$ current, respectively. When this weak-interaction-driven process occurs within the nuclear medium, a wide variety of initial- and final-state configurations becomes possible. Of particular interest are transitions between spinless states, called superallowed $0^+\rightarrow0^+$ nuclear $\beta$ decays, in which Gamow-Teller transitions are strictly forbidden. These purely vector transitions are generally the fastest among all $\beta$ decays and provide the most precise determination of the top-left element, $|V_{ud}|$, of the Cabibbo–Kobayashi–Maskawa (CKM) matrix\,\cite{HaTo2020}. Their master formula is written as  
\begin{equation}\label{master}
    \mathcal{F}t=ft(1+\delta_R')(1-\delta_C+\delta_{NS}) = \frac{K}{2G_F^2|V_{ud}|^2(1+\Delta_R^V)}, 
\end{equation}
where $G_F$ is the Fermi coupling constant\,\cite{PhysRevLett.106.041803,10.21468/SciPostPhysProc.5.016}, and $K=2\pi^3\ln{(2)}\hbar^7c^6/(m_ec^2)^5$. The experimental inputs include the statistical rate function $f$\,\cite{PhysRevC.91.015501,PhysRevC.109.045501} and the partial half-life $t$, collectively denoted as $ft$. These $ft$ values have been measured with sub-percent precision in 15 cases, spanning the mass range from $^{10}$C to $^{74}$Rb\,\cite{HaTo2020}. The theoretical inputs comprise the radiative correction terms $\Delta_R^V$ (nucleus-independent), $\delta_R'$ (nuclear structure-independent), and $\delta_{NS}$ (nuclear structure dependent)\,\cite{PhysRevC.107.035503,PhysRevD.100.013001,TOWNER1992478,PhysRevD.108.053003,particles4040034,PhysRevLett.121.241804}, as well as the isospin-symmetry breaking correction, $\delta_C$, which is the focus of the present work. 

Among the corrections in Eq.\,\eqref{master}, $\delta_C$ varies significantly from one nucleus to another and therefore plays a key role in adjusting the individual experimental $ft$ values\footnote{Within the Standard Model, the corrected $\mathcal{F}t$ values must be nucleus-independent.}, even though its magnitude is typically below 1~\%. This nuclear-structure input has therefore attracted worldwide interest over the past decades. Major developments within various theoretical approaches can be found in Refs.\,\cite{pwl4-7y27,PhysRevC.97.024324,XaNa2022,PhysRevC.109.014317,Xa2017,Dam1969,TOWNER1977269,ToHa2008,PhysRevC.86.054316,PhysRevC.79.035502,PhysRevC.79.064316,nocore,PhysRevC.87.054304,PhysRevC.92.055505,OrBr1985,OrBr1989x,OrBr1995,OrBr1989,MiSch2008,MiSch2009,Xthesis,AUERBACH2022122521,PhysRevLett.106.132502,Calik2013,PhysRevC.88.064318,particles4040038,GRINYER2010236,PhysRevC.109.044302}. However, while this body of work has clarified essential aspects of $\delta_C$, achieving sub-percent precision remains highly challenging, even in the present era of supercomputing. A persistent difficulty in microscopic many-body description arises from the long-range nature of the Coulomb interaction, which induces configuration mixing that extends across multiple oscillator shells, far beyond computationally tractable model spaces. This behavior is reflected in \emph{ab initio} studies based on the no-core shell model\,\cite{nocore} and similarity renormalization group theories\,\cite{particles4040038}, where $\delta_C$ exhibits extremely slow convergence. A comprehensive discussion of how an operator's range affects the convergence of expectation values is presented in Ref.\,\cite{PhysRevC.71.044325}. 

Before reliable first-principles calculations of $\delta_C$ become feasible, it is essential to identify sensitive experimental observables against which phenomenological descriptions can be tested. One established method is to extract low-energy state contributions to $\delta_C$ from the branching ratios of Fermi transitions to non-analog states (isospin-forbidden transitions). Another approach relies on the $ft$ ratio between superallowed $0^+\rightarrow0^+$ nuclear $\beta$ decays of the proton-rich and self-conjugate members of isotriplets\,\cite{pwl4-7y27,HaTo2020,PhysRevLett.112.102502}, which is particularly sensitive to the difference in their respective correction values, $\delta_C(T_z=-1\rightarrow T_z=0)-\delta_C(T_z=0\rightarrow T_z=+1)$. This ratio has been found to exceed unity in at least three cases ($A=26$, $34$, and $38$) with high-precision experimental data. As pointed out in Ref.\,\cite{XaNa2022}, this staggering between the odd-odd and even-even emitters can be related to the Wigner energy\,\cite{SATULA1997103}, which varies sharply as the $N=Z$ line is approached. Additional benchmarks may be obtained indirectly from other weak decays in which stronger isospin-symmetry breaking effects are expected, especially those involving more exotic proton-rich nuclei. For instance, calculations can be performed consistently for the mirror asymmetry of Gamow-Teller matrix elements\,\cite{s2jy-4mdv,PhysRevC.111.015501}, or for superallowed $0^+\rightarrow0^+$ Fermi $\beta$ decays of isoquintets\,\cite{PhysRevC.77.065503}. 

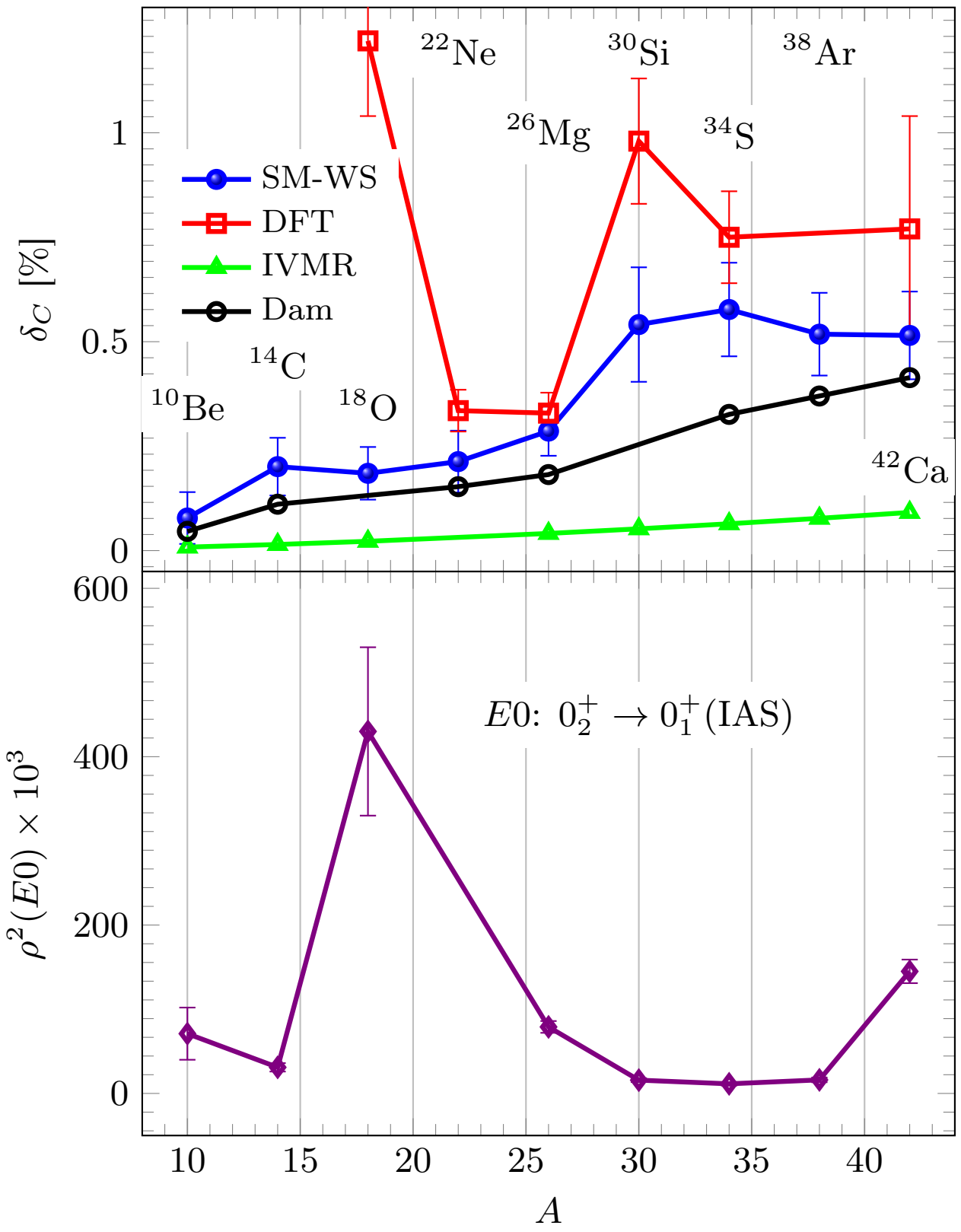
\begin{figure}[ht!]
\centering
\begin{tikzpicture}

\begin{groupplot}[
    group style={group size=1 by 2, vertical sep=0cm},
    xmin=8, xmax=44, 
    width=\linewidth,
    height=0.75\linewidth,
    minor x tick num=4, xmajorgrids, 
]

\nextgroupplot[
    ylabel={$\delta_C$~[\%]},
    ymin=-0.05, ymax=1.3,
    xticklabels=\empty, 
    minor y tick num=12,
    legend style={at={(0.03,0.75)}, anchor=north west, draw=none, legend cell align=left, }
]

\addplot[color=blue,mark=ball,very thick,
    error bars/.cd,
    y dir=both,
    y explicit,
] table [x expr={2*\thisrow{Z}}, y=delta_C, y error=std] {FIG1_data/delta_C_SM-WS.dat};
\addlegendentry{\footnotesize SM-WS}

\addplot[color=red,mark=square,very thick,
    error bars/.cd,
    y dir=both,
    y explicit,
] table [x expr={2*\thisrow{Z}}, y=delta_C, y error=std] {FIG1_data/DFT_delta_C.dat};
\addlegendentry{\footnotesize DFT}

\addplot[color=green,mark=triangle,very thick,
] table [x expr={2*\thisrow{Z}},
         y expr={100*18*(2*\thisrow{Z})^(5/3)*10^(-7)}] {FIG1_data/delta_C_IVMR.dat};
\addlegendentry{\footnotesize IVMR}

\addplot[color=black,mark=o,very thick,
] table [x expr={2*\thisrow{Z}}, y=delta_C] {FIG1_data/Damgaard_delta_C.dat};
\addlegendentry{\footnotesize Dam}

\node[fill=white] at (10,0.35) {$^{10}$Be};
\node[fill=white] at (14,0.45) {$^{14}$C};
\node[fill=white] at (18,0.35) {$^{18}$O};
\node[fill=white] at (22,1.2) {$^{22}$Ne};
\node[fill=white] at (26,1) {$^{26}$Mg};
\node[fill=white] at (30,1.2) {$^{30}$Si};
\node[fill=white] at (34,1) {$^{34}$S};
\node[fill=white] at (38,1.2) {$^{38}$Ar};
\node[fill=white] at (42,0.2) {$^{42}$Ca};

\nextgroupplot[
    ylabel={$\rho^2(E0)\times10^3$},
    ymin=-0.05*1000, ymax=0.62*1000,
    xlabel={$A$}, 
    minor y tick num=8,
    legend style={at={(0.03,0.97)}, anchor=north west, draw=none}
]

\addplot[color=violet,mark=diamond,very thick,
    error bars/.cd,
    y dir=both,
    y explicit,
] table [
    x expr={2*\thisrow{Z}},
    y expr={\thisrow{1000*rho(E0)^2}},
    y error=std
] {FIG1_data/delta_C_IVMR.dat};

\node[fill=white] at (30,450) {$E0$: $0_2^+\rightarrow0_1^+$(IAS)};

\end{groupplot}
\end{tikzpicture}
\caption{\label{fig1}
Illustration of selected $\delta_C$ calculations for the Fermi $T_z=0\rightarrow T_z=+1$ transitions (upper panel) and measured $E0$ transition strengths in daughter nuclei (lower panel). The $\delta_C$ values labeled Dam are calculated using the Damgaard formula\,\cite{Dam1969}. Those labeled IVMR are obtained using the isovector monopole resonance approach of Auerbach\,\cite{AUERBACH2022122521}. The DFT values are taken from the work of the Warsaw group\,\cite{PhysRevC.86.054316,PhysRevC.94.024306}. For the shell model with Woods-Saxon radial wave functions (SM-WS), we employ the values for the radial mismatch term, $\delta_{C2}$, from Ref.\,\cite{pwl4-7y27} (if unavailable, we use those from Ref.\,\cite{XaNa2022}), while the values for the valence-space isospin-mixing term, $\delta_{C1}$, taken from the recent work of Hardy and Towner\,\cite{HaTo2020}. Experimental $E0$ transition strengths are taken from Ref.\,\cite{KIBEDI2022103930}. 
The $x$ axis represents the mass member of each isotriplet.}
\end{figure}

Although these experimental strategies are useful, they provide only partial information, and the absolute $\delta_C$ values remain not entirely constrained. For example, the extraction of isospin-mixing contributions via measurements of non-analog Fermi transitions cannot access states beyond the energy windows allowed by positron emission\,\cite{PhysRevLett.73.396,PhysRevC.102.054325,ToHa2008}. A broad and diverse set of complementary tests is therefore essential to progressively refine theoretical models and move closer to the true $\delta_C$ values. This work focuses on electric monopole ($E0$) transitions, which have recently attracted renewed interest due to advances in experimental techniques\,\cite{MARCHINI2021165860,refId0,KETELHUT2014154,Pakarinen2014,doi:10.7566/JPSCP.6.030023}. As a notable feature, this observable is sensitive to cross-shell configurations, particularly when they exhibit coexistence and mixing of intrinsic shapes\,\cite{KIBEDI2022103930,PhysRevC.95.011301,WOOD1999323}. In particular, $E0$ transitions among the $0^+$ states involved in superallowed $0^+\rightarrow0^+$ nuclear $\beta$ decay are expected to be connected to the configuration mixing responsible for isospin impurity, as quantified by $\delta_C$. 
The present study is further motivated by an apparent anticorrelation between the measured $E0$-transition strengths in the long-lived neutron-rich ($T_z=+1$) members of the isotriplets and selected $\delta_C$ predictions for the corresponding Fermi $T_z=0\rightarrow T_z=+1$ transitions, particularly those obtained using the shell model with Woods–Saxon radial wave functions (SM-WS)\footnote{The large error bars on the SM-WS values arise mainly from the conservative $\pm0.1$~fm uncertainty assigned to the WS diffuseness parameter in Ref.\,\cite{pwl4-7y27}. The uncertainties in the earlier evaluation\,\cite{HaTo2020} are much smaller.}, as illustrated in Fig.\,\ref{fig1}. One may argue that this anticorrelation is not very strong. However, since $\delta_C$ is typically below 1~\% and must be known at the $\mathcal{O}(10^{-4})$ level, even a modest trend of this size is not negligible. The nucleus-to-nucleus variation of $\delta_C$ is also important for testing the conserved-vector-current (CVC) hypothesis, which requires the corrected $\mathcal{F}t$ values to be independent of the nucleus. For instance, the $\mathcal{F}t$ values corrected with the SM-WS results of $\delta_C$ are highly consistent with CVC, whereas those based on density-functional theory agree only poorly~\cite{HaTo2020,PhysRevC.82.065501}. If CVC holds, the true $\delta_C$ is expected to follow the nucleus-to-nucleus trend predicted by SM-WS, up to a possible common offset. Such an offset would leave the $\mathcal{F}t$ values mutually consistent but shift all $\delta_C$ values in the same direction, and hence change $V_{ud}$. If this anticorrelation is physically real, $E0$-transition strengths could be exploited in two ways. First, one can check whether $\delta_C$ and $E0$-transition strengths, obtained from the same wave functions, exhibit the expected correlation throughout the mass range of interest. Second, where $E0$-transition strengths are measured, the calculated values can be compared with experiment as a quantitative test of the wave functions. The purpose of this article is therefore twofold. i) We examine whether the anticorrelation has a theoretical basis, using an analytical two-state mixing model. ii) We assess how well the shell-model wave functions used for $\delta_C$ reproduce the measured $E0$-transition strengths, which, to our knowledge, has not been calculated for these nuclei. The direct systematics check, with a more reliable many-body method, is left for future work. 

This paper is organized as follows. Section~\ref{formalism} outlines the formalism and general properties of $E0$ transitions and related observables, including mean-square radii and neutron-skin thicknesses. In Sec.~\ref{deriv}, an analytical investigation is conducted within the two-state mixing approximation to explore the correlation between $\delta_C$ and $E0$-transition strengths. Section~\ref{shell} presents shell-model calculations of $E0$-transition strengths within the model spaces and effective interactions previously used in $\delta_C$ calculations. A detailed comparison of the results with experimental data is provided. A complementary study based on \emph{ab initio} no-core shell-model (NCSM) calculations for the $A=6$ isotriplets is presented in Sec.\,\ref{NCSM}. A summary and concluding remarks are given in Sec.~\ref{conc}. 

\section{Electric monopole and related observables}\label{formalism}

In contrast to other electromagnetic de-excitation modes, $E0$ transitions between spinless nuclear states cannot proceed via single-photon emission and occur instead through\footnote{Two-photon emission is also allowed, but it is extremely suppressed.} internal conversion or, when energetically allowed, electron-positron pair creation. 
In a truncated model space, the generalized $E0$ transition operator is written as the sum of the proton and neutron square-radius operators, weighted by their effective charges\footnote{In the full Hilbert space, the contribution from neutrons vanishes, since the neutron is an electrically neutral particle.}, 
\begin{equation}\label{eq1}
\hat{T}(E0) = \sum_{q\in {p,n}} e_q \sum_{i=1}^{\mathcal{N}_q} r_i^2,
\end{equation}
where $\mathcal{N}_p = Z$ and $\mathcal{N}_n = N$ denote the proton and neutron numbers, respectively. Eq.\,\eqref{eq1} can be decomposed as $\hat{T}(E0)=\hat{T}^{(0)}(E0) + \hat{T}^{(1)}(E0)$, where the isoscalar component is given by 
\begin{equation}\label{eq2x}
    \hat{T}^{(0)}(E0) = e^{(0)}\sum_{i=1}^A r_i^2, 
\end{equation} 
and the isovector component is  
\begin{equation}\label{eq2}
    \hat{T}^{(1)}(E0) = e^{(1)}\sum_{i=1}^A \tau_{zi} r_i^2. 
\end{equation} 
Here, $A$ is the mass number. The isoscalar and isovector charges are defined as $e^{(0)}=(e_p+e_n)/2$ and $e^{(1)}=(e_n-e_p)/2$, where $e_p$ and $e_n$ denote the proton and neutron effective charges, respectively. Throughout this work, we adopt the isospin convention of $t_z=\tau_z/2=-1/2$ for protons and $1/2$ for neutrons. The diagonal $\hat{T}(E0)$ matrix elements reflect only bulk properties. The diagonal isoscalar matrix element for a given many-particle state can be written as 
\begin{equation}\label{x0}
    \braket{\Psi|\hat{T}^{(0)}(E0)|\Psi}=e^{(0)}A\braket{R_m^2}, 
\end{equation}
where $\braket{R_m^2}$ is the mean-square matter radius. The relation of $\braket{R_m^2}$ to the mean-square proton radius $\braket{R_p^2}$ and neutron-skin thickness $\Delta r_{np}$ is given by
\begin{equation}\label{y0}
    \braket{R_m^2}=\braket{R_p^2}+\frac{N}{A}\left[2\Delta r_{np}\braket{R_p^2}^\frac{1}{2}+(\Delta r_{np})^2\right], 
\end{equation} 
where $\Delta r_{np}=\braket{R_n^2}^\frac{1}{2}-\braket{R_p^2}^\frac{1}{2}$. 
The isovector counterpart reads 
\begin{equation}\label{x1}
\begin{array}{ll}
    \braket{\Psi|\hat{T}^{(1)}(E0)|\Psi}&\displaystyle=e^{(1)}\left[ (N-Z)\braket{R_p^2}+2N\Delta r_{np}\braket{R_p^2}^\frac{1}{2} \right. \\[0.1in] 
    &\displaystyle\left. +N(\Delta r_{np})^2 \right] .
\end{array}
\end{equation} 
Note that $\braket{R_p^2}$ are related to mean-square charge radii, up to a few correction terms\,\cite{PhysRevC.111.024319,PhysRevC.108.064310}. The off-diagonal $\hat{T}(E0)$ matrix elements are related to the dimensionless monopole transition strength $\rho^2(E0)$, which is also experimentally accessible\,\cite{KIBEDI2022103930,PhysRevC.95.011301}. The explicit definition of $\rho(E0)$ is 
\begin{equation}\label{o}
    \rho(E0) = \frac{\braket{\Psi_f|\hat{T}(E0)|\Psi_i}}{eR^2}, 
\end{equation}
where $e$ is the elementary charge and $R=1.2\times A^\frac{1}{3}$~fm provides the conventional nuclear radius scale. 
Since $\rho^2(E0)$ typically lies in the range of $10^{-3}$ or smaller, experimental values are commonly reported as $\rho^2(E0)\times10^3$, and we follow this convention for all numerical values quoted in this work. 
Experimental determination of $\rho^2(E0)$ requires measurements of half-life and electronic factors. More details are described in Ref.\,\cite{KIBEDI2022103930}. 

\section{Evidence from the Two-state mixing approximation}\label{deriv} 

To explore the relation between superallowed $0^+\rightarrow0^+$ nuclear $\beta$ decay and $E0$ transitions in the $T_z=+1$ member of an isotriplet, we first consider the following double-commutator relation, 
\begin{equation}\label{x}
    [F_\mp,[\hat{T}(E0),F_\pm]]=-2\hat{T}^{(1)}(E0), 
\end{equation}
where $F_\pm$ are Fermi operators\footnote{These operators correspond to $\hat{O}_F(\beta^\pm)$ defined in Eq.~(9) of Ref.\,\cite{physics5020026}}. The derivation of Eq.\,\eqref{x} is given in Appendix\,\ref{ss}. 

The matrix element of Eq.\,\eqref{x} does not immediately reveal a correlation between $\delta_C$ and $\rho^2(E0)$, because it involves multiple sets of intermediate states, as illustrated in Eq.\,\eqref{a6}. Nevertheless, this matrix element is highly isospin-protected, as dictated by the selection rules of $F_\pm$. In other words, when isospin is conserved, Eq.\,\eqref{a6} allows only the isobaric analog states (IAS) to contribute, so all other terms arise solely from isospin impurity. Further discussion of this point can be found in Appendix\,\ref{s0}. 

To address the effects of isospin mixing, it is useful to decompose the total nuclear Hamiltonian into 
\begin{equation}
H=H_0+V_\text{INC}, 
\end{equation}
where $H_0$ absorbs all isospin-symmetric components and $V_\text{INC}$ collects the isospin-nonconserving parts of the Coulomb interaction and charge-dependent strong forces. 
Hereafter, we use round and angle brackets to denote eigenstates of $H_0$ and $H$, respectively. 
To first order in $V_\text{INC}$, the admixture amplitude of an excited $0^+$ state $|\Psi)$ into the IAS $|\Psi_\text{IAS})$ in a given nucleus reads 
\begin{equation}\label{alpha1}
\alpha\simeq\frac{(\Psi|V_\text{INC}|\Psi_\text{IAS})}{E_{\Psi_\text{IAS}}-E_{\Psi}},  
\end{equation}
which is valid when $|(\Psi|V_\text{INC}|\Psi_\text{IAS})|\ll |E_{\Psi_\text{IAS}}-E_{\Psi}|$. Here, $E_{\Psi_\text{IAS}}$ and $E_{\Psi}$ are the eigenvalues of $H_0$ corresponding to the states $|\Psi_\text{IAS})$ and $|\Psi)$, respectively. 

Owing to the energy denominator in Eq.\,\eqref{alpha1}, it is natural to simplify Eq.\,\eqref{a6} by assuming a two-state mixing scheme involving only the IAS and the nearest excited $0^+$ state. Although this approximation is generally insufficient for a quantitative description of $\delta_C$, it provides a convenient and transparent framework for investigating the correlation between $\delta_C$ and observables associated with $\hat{T}(E0)$ matrix elements, without relying on a specific nuclear structure model. 

Let $\ket{0^+_\chi,\xi}$ denote the two $0^+$ states retained for each nucleus in the two-state truncation. Here, $\chi=1$ and $2$ label the lower- and higher-energy states, respectively, while $\xi=a$ or $c$ identifies the $T_z=+1$ or $T_z=0$ member of an isotriplet, respectively. The $T_z=-1$ member is not explicitly included in the present investigation because experimental data on $\rho^2(E0)$ are not available for proton-rich nuclei. 
Nevertheless, the $E0$ transition in the neutron-rich member may also constrain $\delta_C$ for the $T_z=-1\to T_z=0$ superallowed $\beta$ decay up to a small mirror asymmetry correction\,\cite{pwl4-7y27,HaTo2020}. 
The general first-order expression of an isospin-mixing amplitude $\alpha_\xi$ is given in Eq.\,\eqref{alpha1}. For an analytical estimate of $\delta_C$, we assume that the isospin-mixing amplitudes are real and have approximately equal magnitudes in the two nuclei, $|\alpha_a|\approx|\alpha_c|$. In other words, $\alpha_a=\alpha$ and $\alpha_c\approx\phi\alpha$, where $\phi=\pm1$ denotes their relative sign. 
Within this framework, the isospin-breaking correction takes the form 
\begin{equation}\label{ccc}
\delta_C \approx \alpha_a^2 + \alpha_c^2 \approx 2\alpha^2, 
\end{equation}
as follows from Eq.\,\eqref{def}. 

For convenience, we define 
\begin{equation*}
\begin{array}{l}
t = \braket{0^+_1,a|\hat T(E0)|0^+_2,a}, \\[0.05in]
d = \braket{0^+_1,c|\hat T(E0)|0^+_1,c}-\braket{0^+_1,a|\hat T(E0)|0^+_1,a}, \\[0.05in]
v= \braket{0^+_1,a|\hat T^{(1)}(E0)|0^+_1,a}. 
\end{array}
\end{equation*}
We also introduce the combinations 
\begin{equation*}
\begin{array}{l}
p=t-2\phi\braket{0^+_1,c|\hat{T}(E0)|0^+_2,c}, \\[0.05in]
k=2d(\braket{0^+_2,c|\hat{T}(E0)|0^+_2,c}-\braket{0^+_1,a|\hat{T}(E0)|0^+_1,a})-4d^2.
\end{array}
\end{equation*}
The off-diagonal element $t$ in the $T_z=+1$ nucleus is related to the monopole transition strength by $t=eR^2\rho(E0)$ [Eq.\,\eqref{o}], with an analogous relation for $\braket{0^+_1,c|\hat T(E0)|0^+_2,c}$ in the $T_z=0$ nucleus. 
In terms of these quantities, Eq.\,\eqref{u2} in Appendix~\ref{s2} becomes 
\begin{equation}\label{ux}
(p^2+k)\,\alpha^2+2dp\,\alpha+(d^2-v^2)=0. 
\end{equation} 
Using the solutions of Eq.\,\eqref{ux}, for $p^2+k\neq0$, in Eq.\,\eqref{ccc} gives 
\begin{equation}\label{u11}
\delta_C\approx2\left|\frac{-dp+\sqrt{p^2v^2-k(d^2-v^2)}}{p^2+k}\right|^2 . 
\end{equation} 
In Eq.\,\eqref{u11}, we adopt the physical solution that gives $\delta_C=0$ in the isospin-symmetry limit. In this limit, the states in the two nuclei are isobaric analogs, so their isoscalar matrix elements are equal and cancel in $d$. The diagonal isovector matrix element vanishes for $T_z=0$, since the corresponding Clebsch–Gordan coefficient, $\braket{10;10|10}$, is zero. Consequently, $d=-v$, and hence $d^2-v^2=0$. The roots of Eq.\,\eqref{ux} then become\footnote{The relative phase of $\ket{0^+_2,a}$ and $\ket{0^+_2,c}$ with respect to the lower states can be chosen freely. Changing the sign of a state flips the sign of $p$ (and of $\alpha$) but leaves Eq.\,\eqref{ux} and $\delta_C$ unchanged. We therefore choose the phases such that $dp>0$.}
$0$ and $-2dp/(p^2+k)$. The first root gives $\delta_C=0$, whereas the second remains finite for $dp\ne0$ and is therefore not consistent with the limit $V_\text{INC}=0$. 

In the limit $p\to0$, Eq.\,\eqref{u11} approaches a finite value, 
\begin{equation}\label{y00}
\delta_C\approx-\frac{2(d^2-v^2)}{k}, 
\end{equation}
which requires $k(d^2-v^2)<0$ for a nonzero, positive correction. 

In the opposite limit $|p|\to\infty$, we obtain  
\begin{equation}\label{y11}
\delta_C\approx\frac{2(|v|-|d|)^2}{p^2}.
\end{equation} 
Therefore, $\delta_C$ decreases asymptotically with increasing $|p|$, and $p$ depends in part on the monopole transition matrix element $t$ [or equivalently, $\rho(E0)$]. 

Although we initially assume approximately equal magnitudes of the isospin-mixing amplitudes, one generally expects $|\alpha_a|>|\alpha_c|$, since $\alpha_c$ receives no contribution from the isotensor component of $V_\text{INC}$ owing to the isosinglet character ($T=0$) of the $|0_2^+,c)$ state. If isospin mixing in the $T_z=0$ nucleus is neglected, so that $\alpha_c\approx0$, as is commonly assumed in previous studies\,\cite{ToHa2008,pwl4-7y27,s2jy-4mdv,PhysRevC.111.015501}, we obtain $p\approx t$, which is proportional to $\rho(E0)$ in the $T_z=+1$ nucleus. 
This approximation is also qualitatively motivated by the isospin selection rules for the $E0$ transitions, which favor a larger contribution from the $T_z=+1$ nucleus to $p$. 
The transition between the $|0_2^+,c)$ and $|0_1^+,c)$ states can proceed only through the isovector component of $\hat{T}(E0)$, whereas both isoscalar and isovector contributions are allowed for the corresponding transition in the $T_z=+1$ nucleus, since the $|0_2^+,a)$ state typically has isospin $T=1$ (a nucleus with $T_z=+1$ has $T\geq1$, so $T=0$ is impossible). Thus, the $E0$ transition strength is generally expected to be larger in the $T_z=+1$ nucleus. 

Furthermore, the diagonal $E0$ matrix element of the isosinglet $|0_2^+,c)$ state has only an isoscalar component, which is proportional to the mean-square matter radius [Eq.\,\eqref{x0}]. In the absence of substantial shape coexistence, we may approximate this matrix element by that of the $|0_1^+,c)$ state, i.e., 
\begin{equation}\label{equal}
\braket{0^+_2,c|\hat T(E0)|0^+_2,c}\approx\braket{0^+_1,c|\hat T(E0)|0^+_1,c}, 
\end{equation} 
so that $k\approx-2d^2$. 
In particular, the $0_1^+$ state of the $T_z=0$ nucleus is the ground state or an isomer, for some of which charge radii have been compiled\,\cite{OHAYON2025101732,AngMari2013}, so the corresponding diagonal $E0$ matrix element could in principle be constrained by experiment. 

\begin{figure}[ht!]
\centering
\begin{tikzpicture}

\begin{groupplot}[
    group style={group size=1 by 2, horizontal sep=0cm, vertical sep=0cm},
    width=0.98\linewidth,
    height=0.85\linewidth,
    minor x tick num=10,
    minor y tick num=8,
    ymin=0.002, 
    ymax=100, 
    xmin=-1, 
    xmax=400, 
]

\nextgroupplot[
    ymode=log, 
    ylabel={$\delta_C$~[\%]},
    legend style={at={(0.97,0.45)}, anchor=north east, draw=none, legend cell align=left}, legend columns=3, 
    xticklabels={}
]

\addplot[
    solid, 
    color=brown,
    mark=o,
    mark options={draw=brown, fill=brown},
    mark repeat=20,
    very thick
] table [x expr=\thisrowno{0},y expr=\thisrowno{1}] {FIG4_data/10B.dat};
\addlegendentry{$^{10}$Be}

\addplot[
    solid, 
    color=blue,
    mark=square,
    mark options={draw=blue, fill=blue},
    mark repeat=20, 
    very thick
] table [x expr=\thisrowno{0},y expr=\thisrowno{1}] {FIG4_data/14N.dat};
\addlegendentry{$^{14}$C}

\addplot[
    solid, 
    color=green,
    mark=triangle,
    mark options={draw=green, fill=green},
    mark repeat=20, 
    very thick
] table [x expr=\thisrowno{0},y expr=\thisrowno{1}] {FIG4_data/18F.dat};
\addlegendentry{$^{18}$O}

\addplot[
    solid, 
    color=red,
    mark options={draw=red, fill=red},
    mark repeat=20,
    mark=pentagon,
    very thick
] table [x expr=\thisrowno{0},y expr=\thisrowno{1}] {FIG4_data/22Na.dat};
\addlegendentry{$^{22}$Ne}

\addplot[
    solid, 
    color=black,
    mark=diamond,
    mark options={draw=black, fill=black},
    mark repeat=20,
    very thick
] table [x expr=\thisrowno{0},y expr=\thisrowno{1}] {FIG4_data/26Al.dat};
\addlegendentry{$^{26}$Mg}

\addplot[
    solid, 
    color=lime,
    mark=x,
    mark options={draw=lime, fill=lime},
    mark repeat=20,
    very thick
] table [x expr=\thisrowno{0},y expr=\thisrowno{1}] {FIG4_data/30P.dat};
\addlegendentry{$^{30}$Si}

\addplot[
    solid, 
    color=gray,
    mark=+,
    mark options={draw=gray, fill=gray},
    mark repeat=20,
    very thick
] table [x expr=\thisrowno{0},y expr=\thisrowno{1}] {FIG4_data/34Cl.dat};
\addlegendentry{$^{34}$S}

\addplot[
    solid, 
    color=purple,
    mark=*,
    mark options={draw=purple, fill=purple},
    mark repeat=20,
    very thick
] table [x expr=\thisrowno{0},y expr=\thisrowno{1}] {FIG4_data/38K.dat};
\addlegendentry{$^{38}$Ar}

\addplot[
    solid, 
    color=magenta,
    mark=square*,
    mark options={draw=magenta, fill=magenta},
    mark repeat=20,
    very thick
] table [x expr=\thisrowno{0},y expr=\thisrowno{1}] {FIG4_data/42Sc.dat};
\addlegendentry{$^{42}$Ca}

\nextgroupplot[
    ymode=log, 
    ylabel={$\delta_C$~[\%]},
    xlabel={$\rho^2(E0)\times10^3$},
    legend style={at={(0.97,0.69)}, anchor=north east, draw=none, legend cell align=left}, legend columns=1, 
    ymin=0.2e-5, 
    ymax=100, 
]

\addplot[
    solid, 
    color=red,
    mark=square,
    mark options={draw=red, fill=red},
    mark repeat=20,
    very thick
] table [x=t2,y=HF] {FIG4_data/E0_adjust.dat};
\addlegendentry{HF} 
\addplot[
    solid, 
    color=blue,
    mark=o,
    mark options={draw=blue, fill=blue},
    mark repeat=20,
    very thick
] table [x=t2,y=HF0.005] {FIG4_data/E0_adjust.dat};
\addlegendentry{$T_{11}^{cc}$ reduced by 0.5~\%}
\addplot[
    solid, 
    color=green,
    mark=triangle,
    mark options={draw=green, fill=green},
    mark repeat=20,
    very thick
] table [x=t2,y=HF0.008] {FIG4_data/E0_adjust.dat};
\addlegendentry{$T_{11}^{cc}$ reduced by 0.8~\%}
\addplot[
    solid, 
    color=black,
    mark=pentagon,
    mark options={draw=black, fill=black},
    mark repeat=20,
    very thick
] table [x=t2,y=HF0.01] {FIG4_data/E0_adjust.dat};
\addlegendentry{$T_{11}^{cc}$ reduced by 1~\%}
\addplot[
    solid, 
    color=magenta,
    mark=diamond,
    mark options={draw=magenta, fill=magenta},
    mark repeat=20,
    very thick
] table [x=t2,y=HF0.012] {FIG4_data/E0_adjust.dat};
\addlegendentry{$T_{11}^{cc}$ reduced by 1.2~\%}
\addplot[
    solid, 
    color=orange,
    mark=+,
    mark options={draw=orange, fill=orange},
    mark repeat=20,
    very thick
] table [x=t2,y=HF0.014] {FIG4_data/E0_adjust.dat};
\addlegendentry{$T_{11}^{cc}$ reduced by 1.4~\%}
\addplot[
    solid, 
    color=lime,
    mark=square*,
    mark options={draw=lime, fill=lime},
    mark repeat=20,
    very thick
] table [x=t2,y=HF0.016] {FIG4_data/E0_adjust.dat};
\addlegendentry{$T_{11}^{cc}$ reduced by 1.6~\%}

\node[] at (50,0.01) {$^{42}$Ca};

\addplot[draw=none, fill=yellow, fill opacity=0.5, forget plot]
    coordinates {(131,1e-6) (159,1e-6) (159,100) (131,100)} \closedcycle;

\addplot[draw=none, fill=gray, fill opacity=0.5, forget plot]
    coordinates {(-1,0.377) (400,0.377) (400,0.583) (-1,0.583)} \closedcycle;

\end{groupplot}

\end{tikzpicture}
\caption{\label{fig4} Correlation between $\delta_C$ ($T_z=0\rightarrow T_z=+1$) and $\rho^2(E0)$ in the daughter nuclei, from the two-state mixing approximation, Eq.\,\eqref{u11}. Upper panel shows all transitions in Fig.\,\ref{fig1}, with radii and neutron-skin thicknesses from Hartree-Fock calculations using the SLy5 interaction\,\cite{BENNACEUR200596,CHABANAT1998231}. Lower panel shows the sensitivity to the Hartree-Fock input for $^{42}$Ca, with the matrix element $T^{cc}_{11}=\braket{0_1^+,c|\hat{T}(E0)|0_1^+,c}$ reduced by the indicated percentages while all other inputs are unchanged. The vertical yellow band indicates the experimental $\rho^2(E0)$ value of $^{42}$Ca with its uncertainty\,\cite{KIBEDI2022103930}. The horizontal gray band indicates the shell-model value of $\delta_C$ with its uncertainty, taken from Ref.\,\cite{pwl4-7y27}. The decrease of $\delta_C$ with $\rho^2(E0)$ is preserved, while the absolute values are highly sensitive to the input. } 
\end{figure}
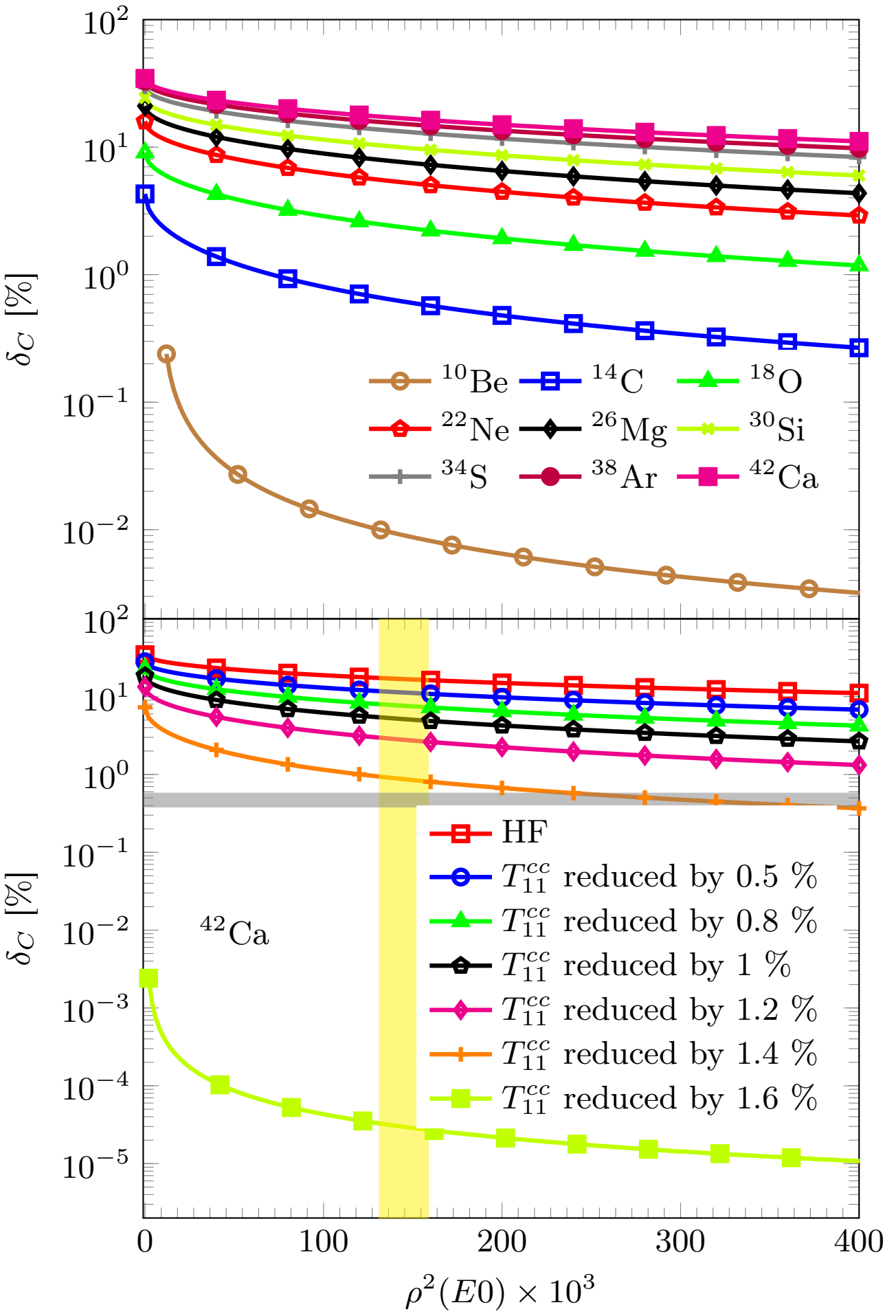 

To visualize the correlation between $\delta_C$ and $\rho^2(E0)$ according to Eq.\,\eqref{u11}, we evaluate $d$ and $v$ from the diagonal $\hat{T}(E0)$ matrix elements, employing mean-square radii and neutron-skin thicknesses obtained from Hartree-Fock (HF) calculations using the SLy5 interaction\,\cite{BENNACEUR200596,CHABANAT1998231}. The bare charges, $e_p=e$ and $e_n=0$, are used for this evaluation, without renormalization of $\hat{T}(E0)$. 
In addition, we adopt the approximation in Eq.\,\eqref{equal}, so that $k\approx-2d^2$, and treat $t=eR^2\rho(E0)$ as a free variable. 
The upper panel of Fig.\,\ref{fig4} shows the resulting $\delta_C$ values as functions of $\rho^2(E0)$ in the domain from 0 to 400, for all transitions presented in Fig.\,\ref{fig1}. In all cases, $\delta_C$ decreases with increasing $\rho^2(E0)$, which is qualitatively consistent with the shell-model results for $\delta_C$ and experimental $\rho^2(E0)$ values displayed in Fig.\,\ref{fig1}. Notably, $\delta_C$ changes most steeply at small $\rho^2(E0)$. In the limits of small and large $\rho^2(E0)$, $\delta_C$ approaches the analytical expressions of Eqs.\,\eqref{y00} and \eqref{y11}, respectively. 

We recall that the present two-state treatment is not expected to reach the $\mathcal{O}(10^{-4})$ precision required for the extraction of $V_{ud}$. As displayed in the upper panel of Fig.\,\ref{fig4}, although $\delta_C$ decreases consistently with increasing $\rho^2(E0)$, the estimated $\delta_C$ values are generally larger than 1\,\% and increase gradually with mass, without noticeable shell-structure effects. This behavior contrasts with the results obtained from microscopic calculations\,\cite{HaTo2020,ToHa2008,pwl4-7y27,PhysRevLett.106.132502}. 
In addition to the two-state restriction, the HF input may also contribute to these discrepancies, in particular through the absence of beyond-mean-field correlations. 
To examine the sensitivity to the HF input, the lower panel of Fig.\,\ref{fig4} shows
the same plot for $^{42}$Ca, with the diagonal matrix element
$\braket{0_1^+,c|\hat{T}(E0)|0_1^+,c}$ varied relative to its HF value. 
We see that a reduction in this diagonal element of about 1.5\,\% brings $\delta_C$ below 1\,\% at the experimental value of $\rho^2(E0)$, consistent with the typical magnitude of $\delta_C$ obtained in microscopic calculations\,\cite{HaTo2020,ToHa2008,pwl4-7y27,PhysRevLett.106.132502}. 
We also note that a similar two-state model has been shown to capture the essential features of Gamow-Teller transitions\,\cite{PhysRevC.111.015501,s2jy-4mdv}, which are generally more challenging to describe because of their spin-flip character. 

\section{Shell-model calculations}\label{shell}

To assess the reliability of the SM-WS values of $\delta_C$, we examine whether the corresponding model spaces and effective interactions reproduce the experimental $\rho^2(E0)$ values in the $T_z=+1$ nuclei. 
This comparison provides a direct test of the calculated nuclear wave functions, particularly their cross-shell components, which are responsible for $E0$ transitions. We infer the implications for $\delta_C$ from the anticorrelation derived in Sec.~\ref{deriv}. 

In general, shell-model calculations of Fermi and $E0$ transition matrix elements cannot be performed on an exactly equal footing, particularly when phenomenological effective interactions are employed. While $F_\pm$ are largely protected by isospin symmetry, $\hat{T}(E0)$ can undergo a substantial renormalization within the valence space and is therefore generally more challenging to evaluate quantitatively. 
In the absence of exact isospin symmetry, the renormalization of $F_\pm$ can be implicitly accounted for through an \emph{ad hoc} term arising from the mismatch between proton and neutron radial wave functions\,\cite{pwl4-7y27,XaNa2022}. 
This radial-mismatch correction is conventionally evaluated using Woods--Saxon eigenfunctions, where the potential depth and length parameters are constrained by separation energies and charge radii, respectively\,\cite{pwl4-7y27}. Although the same procedure could also be applied to the evaluation of $\rho^2(E0)$, it would likely account for only a minor fraction of the total renormalization, since $\hat{T}(E0)$ can connect orbitals in different major shells, a mechanism similar to that investigated in Ref.\,\cite{t69f-fc4p}, even when the basis functions are isospin invariant\footnote{The monopole $r^2$ operator has non-zero off-diagonal matrix elements ($\Delta N=2$) in a harmonic oscillator basis.}. 

\begin{table*}[ht!]
\centering
\caption{Comparison of $E0$-transition strengths between shell-model results and experimental data for the $T_z=+1$ and nearby nuclei. Results obtained in both $2\hbar\Omega$-truncated and full model spaces are listed to illustrate the sensitivity to the model-space truncation. The effective charges are given in units of the elementary charge. 
}
\begin{threeparttable}
\begin{ruledtabular}
\begin{tabular}{l l l l c c c c c}
\multirow{2}{*}{Nuclei} & \multirow{2}{*}{Model Spaces} & \multirow{2}{*}{$\tilde{N}_\text{max}\hbar\Omega$\tnote{b}} & \multirow{2}{*}{Interactions} & \multicolumn{2}{c}{Effective Charges} & \multicolumn{3}{c}{$\rho^2(E0)\times10^3$} \\
\cline{5-9}
  &  &  &  & Protons & Neutrons & $2\hbar\Omega$\tnote{c} & Full Space & Experiment\,\cite{KIBEDI2022103930} \\
\hline
$^{10}$Be	& $p$ & $0\hbar\Omega$ & -- & -- & -- & 0 & 0  & 71(31) \\
\hline
$^{14}$C	& ZBM & $2\hbar\Omega$ & REWIL\,\cite{PhysRevC.7.974} & 1.5 & 0.5 & 4.209 & 4.209 & 31(5) \\
    & &   & REWILcd\,\cite{OrBr1989x} & 1.5 & 0.5 & 4.278 & 4.278 &  \\
    & &   & ZBMI\,\cite{ZBM1968}  & 1.5 & 0.5 & 5.978 & 5.978 &  \\
    & &  & ZBMII\,\cite{ZBM1968} & 1.5 & 0.5 & 6.922 & 6.922 &  \\
$^{16}$O & ZBM & $4\hbar\Omega$ & REWIL & 1.5 & 0.5 & 9.736 & 36.769 & 151(18) \\
    &  & & REWILcd & 1.5 & 0.5 & 11.655 & 38.73 & \\
    &   & & ZBMI  & 1.5 & 0.5 & 0 & 100.163 &  \\
    &   & & ZBMII & 1.5 & 0.5 & 0 & 91.805 &  \\
$^{18}$O & ZBM & $4\hbar\Omega$ & REWIL & 1.5 & 0.5 & 19.398 & 91.568 & 430(100) \\
    &  & & REWILcd & 1.5 & 0.5 & 56.111 & 128.689 & \\
    &   & & ZBMI  & 1.5 & 0.5 & 1.59 & 33.466 &  \\
    &   & & ZBMII & 1.5 & 0.5 & 3.24 & 65.592 &  \\
$^{20}$Ne & ZBM & $4\hbar\Omega$ & REWIL & 1.5 & 0.5 & 26.457 & 0.071 & 380(140)\\
    &   & & REWILcd & 1.5 & 0.5 & 24.587 & 0.321 & \\
    &   & & ZBMI  & 1.5 & 0.5 & 0.77 & 12.81 &  \\
    &   & & ZBMII & 1.5 & 0.5 & 0.016 & 4.205 &  \\
$^{22}$Ne & ZBM & $4\hbar\Omega$ & REWIL & 1.5 & 0.5 & 0.013 & 25.745 & N.A.\tnote{a}\\
    &   & & REWILcd & 1.5 & 0.5 & 1.121 & 30.603 & \\
    &   & & ZBMI  & 1.5 & 0.5 & 1.44 & 13.73 &  \\
    &   & & ZBMII & 1.5 & 0.5 & 1.989 & 16.66 &  \\
$^{24}$Mg & ZBM & $4\hbar\Omega$ & REWIL & 1.5 & 0.5 & 2.295 & 43.242 & 380(70)\\
    &   & & REWILcd & 1.5 & 0.5 &1.19 & 42.441 & \\
    &   & & ZBMI  & 1.5 & 0.5 & 1.951 & 8.177 &  \\
    &   & & ZBMII & 1.5 & 0.5 & 4.981 & 11.683 &  \\
\hline
$^{26}$Mg & $sd$ & $0\hbar\Omega$ & -- & -- & -- & 0 & 0 & 79(7) \\
$^{30}$Si & $sd$ & $0\hbar\Omega$ & -- & -- & -- & 0 & 0 & 15.8(23) \\
$^{34}$S & $sd$ & $0\hbar\Omega$ & -- & -- & -- & 0 & 0 & 11.4(21) \\
\hline
$^{38}$Ar & ZBM2 & $10\hbar\Omega$ &ZBM2-mod\,\cite{Bis2014}& 1.5 & 0.5 & 0.758 & 2.333 & 16.1(28) \\
$^{40}$Ca & ZBM2 & $12\hbar\Omega$ &ZBM2-mod\,\cite{Bis2014}& 1.5 & 0.5 & 0 & 0.394 & 25.9(16) \\
$^{42}$Ca & ZBM2 & $14\hbar\Omega$ &ZBM2-mod& 1.5 & 0.5 & 4.772 & 38.119 & 145(14) \\
$^{44}$Ca & ZBM2 & $16\hbar\Omega$ &ZBM2-mod& 1.5 & 0.5 & 1 & 22.302 & 160(60) \\
\end{tabular}
\end{ruledtabular}
\begin{tablenotes}
{ \raggedright
\item[a] Experimental data are not available. \\
\item[b] Maximum number of $\hbar\Omega$ excitations across major shells.  \\
\item[c] Results obtained in the $2\hbar\Omega$-truncated model space.  \\
}
\end{tablenotes}
\end{threeparttable}
\label{tab1}
\end{table*}

We therefore use a harmonic-oscillator basis and account for the renormalization of the $\hat{T}(E0)$ operator through effective charges, taken from $E2$-transition systematics, as is customary in shell-model calculations\footnote{Experimental data on $E0$ transitions are too scarce to allow a reliable extraction of effective charges.}. The model spaces and effective interactions are chosen consistently with those used in the recent shell-model calculations of $\delta_C$\,\cite{pwl4-7y27}. All these shell-model inputs are summarized in Table\,\ref{tab1}. In this section, we consider the neutron-rich ($T_z=+1$) members of the isotriplets from $^{10}$Be to $^{42}$Ca, as well as nearby nuclei for which experimental $\rho^2(E0)$ values have been published in Ref.\,\cite{KIBEDI2022103930}. 

Since off-diagonal matrix elements of $\hat{T}(E0)$ vanish within a single-shell model space\,\cite{WOOD1999323}, the $p$- and $sd$-shell model spaces used in previous evaluations of $\delta_C$\,\cite{HaTo2020,pwl4-7y27} cannot describe nonzero $\rho^2(E0)$ values, regardless of the interaction. For example, Ref.\,\cite{pwl4-7y27} used the $p$ shell for $A=10$ and $14$ and the $sd$ shell for $26\le A\le34$. However, the experimental $\rho^2(E0)$ values for some $T_z=+1$ nuclei in these regions, listed in Table\,\ref{tab1}, are not negligible, although they tend to be suppressed toward the middle of the shells, as shown in the lower panel of Fig.\,\ref{fig1}. 

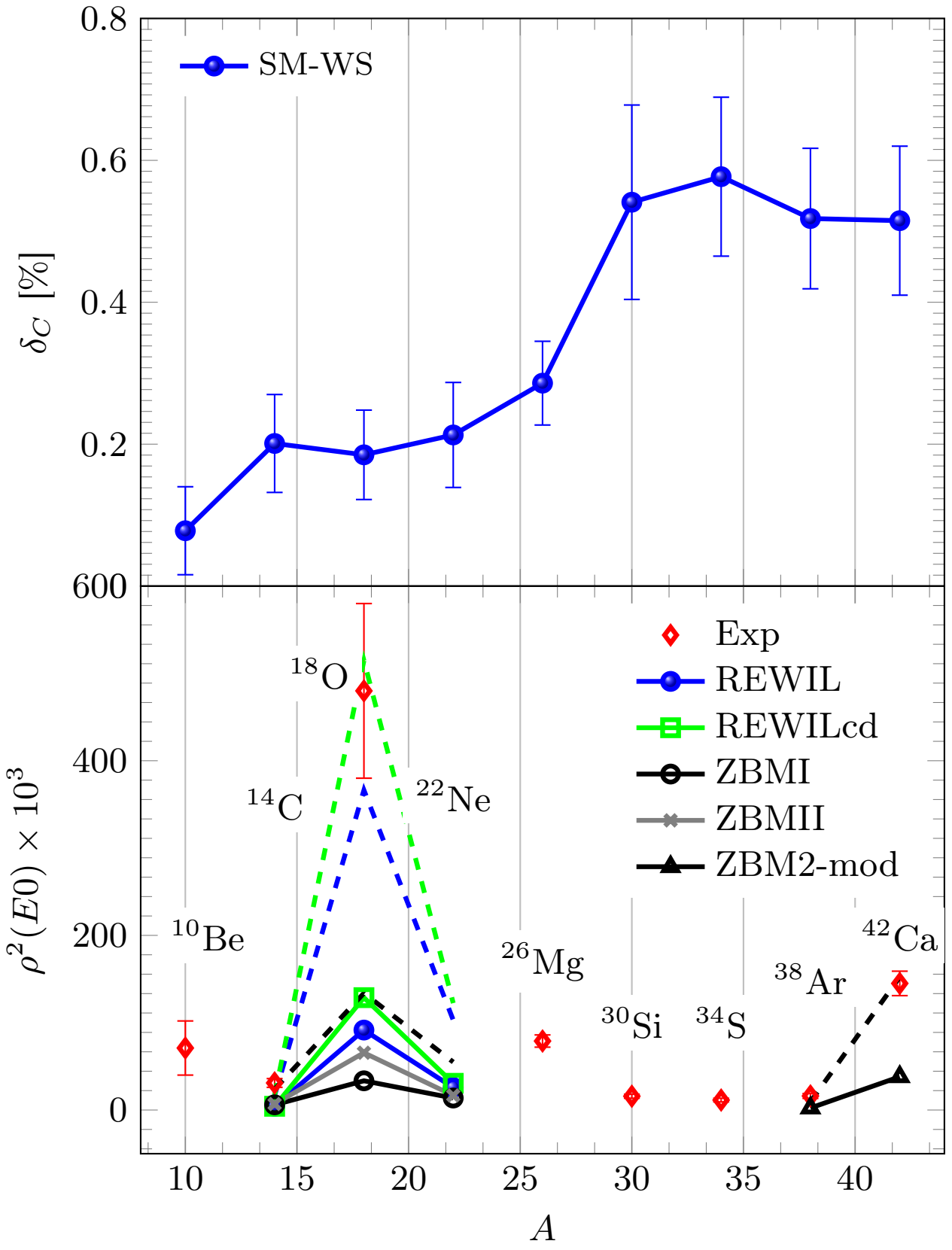
\begin{figure}[ht!]
\centering
\begin{tikzpicture}

\begin{groupplot}[
    group style={group size=1 by 2, vertical sep=0cm},
    width=\linewidth,
    height=0.76\linewidth,
    minor x tick num=2,
    minor y tick num=8,
    xmajorgrids, 
]

\nextgroupplot[
    ylabel={$\delta_C$~[\%]},
    ymin=0, ymax=0.8,
    xmin=8, xmax=44, 
    xticklabels=\empty, 
    minor y tick num=12,
    legend style={at={(0.03,0.97)}, anchor=north west, draw=none, legend cell align=left, }
]

\addplot[color=blue,mark=ball,very thick,
    error bars/.cd,
    y dir=both,
    y explicit,
] table [x expr={2*\thisrow{Z}}, y=delta_C, y error=std] {FIG1_data/delta_C_SM-WS.dat};
\addlegendentry{\footnotesize SM-WS}


\nextgroupplot[
    xmin=8, xmax=44, 
    ymin=-0.05*1000, ymax=0.6*1000,
    ylabel={$\rho^2(E0)\times10^3$},
    xlabel=$A$, 
    legend style={at={(0.97,0.97)}, anchor=north east, draw=none, legend cell align=left}, 
]

\addplot[
    color=red,
    only marks,
    mark=diamond,
    very thick,
    error bars/.cd,
    y dir=both,
    y explicit
] table [x=A,y=Exp,y error=std] {FIG2_data/E0_exp.dat};
\addlegendentry{Exp}

\addplot[
    color=blue,
    mark=ball,
    very thick
] table [x=A,y={rho^2(E0)*1000}] {FIG2_data/E0_REWIL.dat};
\addlegendentry{REWIL}

\addplot[
    color=green,
    mark=square,
    very thick
] table [x=A,y={rho^2(E0)*1000}] {FIG2_data/E0_REWILcd.dat};
\addlegendentry{REWILcd} 

\addplot[
    color=black,
    mark=o,
    very thick
] table [x=A,y={rho^2(E0)*1000}] {FIG2_data/E0_ZBMI.dat};
\addlegendentry{ZBMI}

\addplot[
    color=gray,
    mark=x,
    very thick
] table [x=A,y={rho^2(E0)*1000}] {FIG2_data/E0_ZBMII.dat};
\addlegendentry{ZBMII}


\addplot[
    color=black,
    mark=triangle,
    very thick
] table [x=A,y={rho^2(E0)*1000}] {FIG2_data/E0_ZBM2-mod.dat};
\addlegendentry{ZBM2-mod}

\addplot[
    dashed, 
    color=blue,
    no marks,
    very thick
] table [x=A,y expr=4*\thisrow{rho^2(E0)*1000}] {FIG2_data/E0_REWIL.dat};

\addplot[
    dashed, 
    color=green,
    no marks,
    very thick
] table [x=A,y expr=4*\thisrow{rho^2(E0)*1000}] {FIG2_data/E0_REWILcd.dat};

\addplot[
    dashed, 
    color=black,
    no marks,
    very thick
] table [x=A,y expr=4*\thisrow{rho^2(E0)*1000}] {FIG2_data/E0_ZBMI.dat};

\addplot[ 
    dashed, 
    color=black,
    no marks,
    very thick
] table [x=A,y expr=4*\thisrow{rho^2(E0)*1000}] {FIG2_data/E0_ZBM2-mod.dat};

\node[fill=white] at (axis cs:11,200)
{$^{10}$Be};
\node[fill=white] at (axis cs:14,350)
{$^{14}$C};
\node[fill=white] at (axis cs:16,500)
{$^{18}$O};
\node[fill=white] at (axis cs:22,360)
{$^{22}$Ne};
\node[fill=white] at (axis cs:26,170) {$^{26}$Mg};
\node[fill=white] at (axis cs:30,100) {$^{30}$Si};
\node[fill=white] at (axis cs:34,100) {$^{34}$S};

\node[fill=white] at (axis cs:38,150)
{$^{38}$Ar};
\node[fill=white] at (axis cs:42,200)
{$^{42}$Ca};


\end{groupplot}

\end{tikzpicture}
\caption{\label{fig2} The upper and lower panels show the SM-WS values of $\delta_C$ (same as in Fig.\,\ref{fig1}) and the $E0$-transition strengths for $T_z=+1$ nuclei, respectively, as functions of the mass number $A$. The dashed curves in the corresponding colors show the results obtained with the modified effective charges listed in Table~\ref{tab1}. The calculated $E0$-transition strengths for $^{10}$Be in the $p$-shell model space and for $^{26}$Mg, $^{30}$Si, and $^{34}$S in the $sd$-shell model space are zero and are therefore not shown.}
\end{figure} 

The relatively strong $E0$ transitions in $^{10}$Be and $^{14}$C, namely $\rho^2(E0)\times10^3=71(31)$ and $31(5)$, respectively\,\cite{KIBEDI2022103930}, point to cross-shell excitations out of the $p$ shell. Since the $\hat{T}(E0)$ operator changes the number of oscillator quanta by $0$ or $\pm2$, these are excitations of the $2\hbar\omega$ type, and in principle higher ones in steps of $2\hbar\omega$. Given the anticorrelation identified in Sec.\,\ref{deriv}, the $\delta_C$ values obtained in a single-shell space for $^{10}$B and $^{14}$N are therefore likely to be overestimated. The same conclusion should also hold, up to a subdominant mirror-asymmetry correction\,\cite{pwl4-7y27}, for the superallowed $0^+\rightarrow0^+$ nuclear $\beta$ decays of $^{10}$C and $^{14}$O. 

In the $sd$-shell region, sizable $\rho^2(E0)\times10^3$ values are also found experimentally for $^{26}$Mg, $^{30}$Si and $^{34}$S, namely 79(7), 15.8(23) and 11.4(21), respectively\,\cite{KIBEDI2022103930}. Hence, unless the model space is extended to include the relevant $2\hbar\omega$ and higher cross-shell excitations, the $\delta_C$ values obtained for the superallowed $0^+\rightarrow0^+$ $\beta$ decays of the corresponding $T_z=-1$ and $T_z=0$ nuclei should be regarded with caution. 

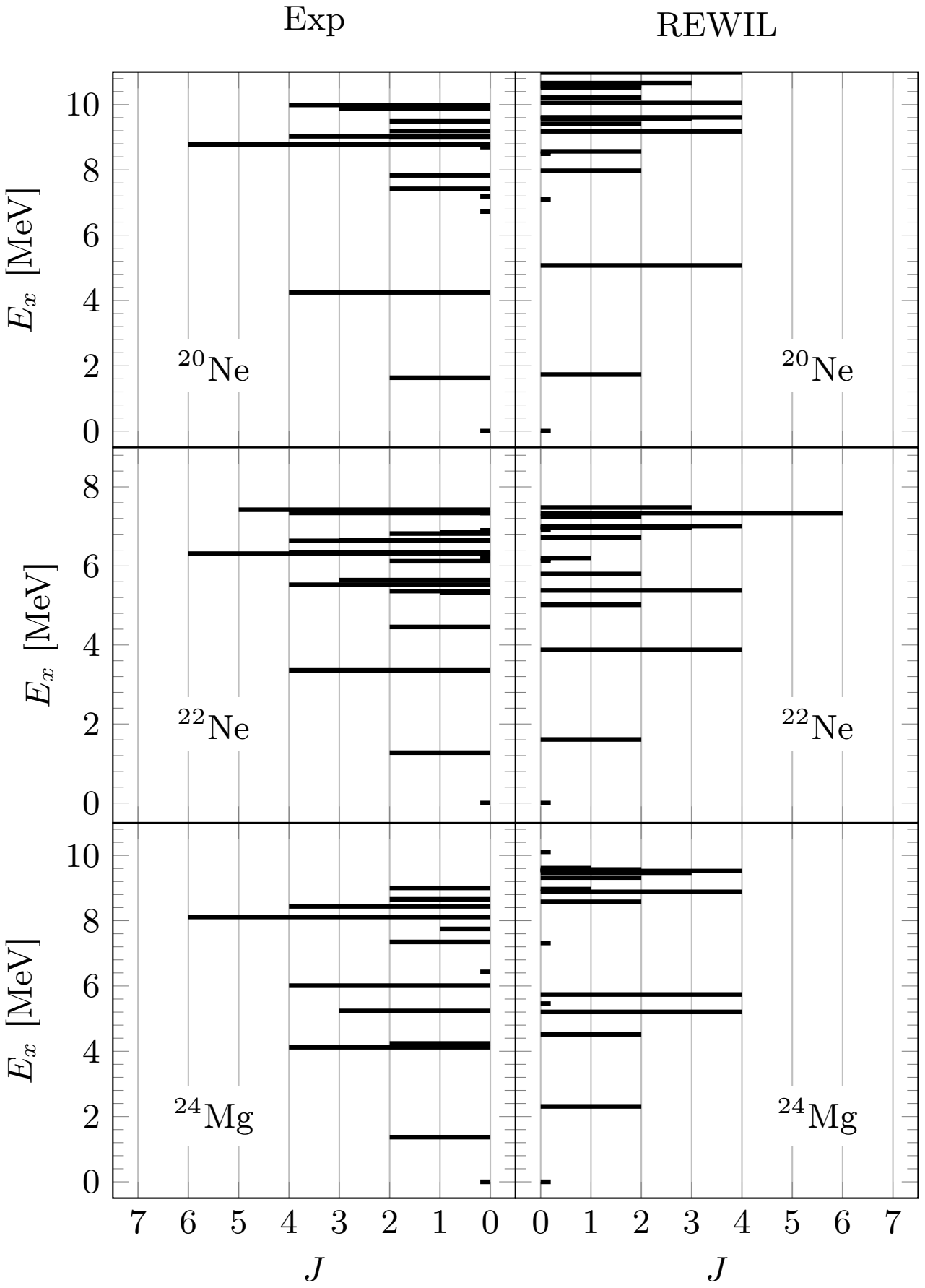
\begin{figure}[ht!]
\centering
\begin{tikzpicture}
\centering
\begin{groupplot}[group style={group size=2 by 4, vertical sep=0cm, horizontal sep=0cm}, 
width=0.294\textwidth, height=0.28\textwidth, 
minor y tick num=4, xtick pos=both, ytick pos=both, xmajorgrids, ylabel={$E_x$~[MeV]}]

\nextgroupplot[x dir=reverse, mark=*, xcomb, legend style={at={(0.98,0.8)}, anchor=north east,legend columns=1, draw=none},legend cell align={left}, ytick={0,2,4,6,8,10,12}, ymin=-0.5, ymax=11, xmin=-0.5, xmax=7.5, xtick={0,1,2,3,4,5,6,7}, xticklabels=\empty, ylabel={$E_x$~[MeV]}, title={Exp} ]

\node[fill=white] at (5.5,2) {$^{20}$Ne} ;
\addplot+[very thick, color=black, no marks] table[y=Ex, x=J] {
    Ex      J
    0.000   0.2
    1.634   2
    4.248   4
    6.725   0.2
   7.191   0.2
   7.422   2
    7.833   2
    8.700   0.2
    8.778   6
    9       2
    9.031   4
    9.196   2
    9.487   2
    9.873   3
    9.935   1
    9.990   4
    };
\nextgroupplot[mark=*, xcomb, legend style={at={(0.98,0.8)}, anchor=north east,legend columns=1, draw=none},legend cell align={left}, ytick={0,2,4,6,8,10,12}, ymin=-0.5, ymax=11, xmin=-0.5, xmax=7.5, xtick={0,1,2,3,4,5,6,7}, ylabel=\empty, yticklabel pos=right, xticklabels=\empty, yticklabels=\empty, title={REWIL}]

\node[fill=white] at (5.5,2) {$^{20}$Ne} ;
\addplot+[very thick, color=black, no marks] table[y=Ex, x=J] {
Ex      J
0	    0.2
1.732	2
5.074	4
7.093	0.2
7.973	2
8.496	0.2
8.569	2
9.183	4
9.411	2
9.57	3
9.611	4
10.048	4
10.213	2
10.532	2
10.66	3
10.982	4
11.146	1
    };

\nextgroupplot[x dir=reverse, mark=*, xcomb, legend style={at={(0.98,0.8)}, anchor=north east,legend columns=1, draw=none},legend cell align={left}, ytick={0,2,4,6,8,10}, ymin=-0.5, ymax=9, xmin=-0.5, xmax=7.5, xtick={0,1,2,3,4,5,6,7}, ylabel={$E_x$~[MeV]}, xticklabels=\empty] 
\node[fill=white] at (5.5,2) {$^{22}$Ne} ;
\addplot+[very thick, color=black, no marks] table[y=Ex, x=J] {
    Ex      J
    0.000   0.2
    1.275   2
    3.357   4
    4.456   2
    5.329   1
    5.363   2
    5.523   4
    5.641   3
    6.119   2
    6.235   0.2
    6.311   6
    6.345   4
    6.636   3
    6.636   4
    6.819   2
    6.854   1
    6.900   0.2
    7.341   0.2
    7.341   4
    7.423   5 
    };
\nextgroupplot[mark=*, xcomb, legend style={at={(0.98,0.8)}, anchor=north east,legend columns=1, draw=none},legend cell align={left}, ytick={0,2,4,6,8,10}, ymin=-0.5, ymax=9, xmin=-0.5, xmax=7.5, xtick={0,1,2,3,4,5,6,7}, ylabel=\empty, yticklabel pos=right, xticklabels=\empty, yticklabels=\empty]
\node[fill=white] at (5.5,2) {$^{22}$Ne} ;

\addplot+[very thick, color=black, no marks] table[y=Ex, x=J] {
Ex      J
0.000   0.2
1.609	2
3.876	4
5.017	2
5.381	4
5.795	2
6.124	0.2
6.205	1
6.718	2
6.906	0.2
6.975	3
7.009	4
7.238	2
7.338	6
7.48	3
   };

\nextgroupplot[x dir=reverse, mark=*, xcomb, xlabel={$J$}, legend style={at={(0.98,0.8)}, anchor=north east,legend columns=1, draw=none},legend cell align={left}, ytick={0,2,4,6,8,10,12}, ymin=-0.5, ymax=11, xmin=-0.5, xmax=7.5, xtick={0,1,2,3,4,5,6,7}, ylabel={$E_x$~[MeV]} ] 
\node[fill=white] at (5.5,2) {$^{24}$Mg} ;
\addplot+[very thick, color=black, no marks] table[y=Ex, x=J] {
Ex   J
0.000   0.2
1.369   2
4.123   4
4.238   2
5.235   3
6.010   4
6.432   0.2
7.349   2
7.748   1
8.113   6
8.439   4
8.655   2
9.004   2 
    };
\nextgroupplot[mark=*, xcomb, xlabel={$J$}, legend style={at={(0.98,0.8)}, anchor=north east,legend columns=1, draw=none},legend cell align={left}, ytick={0,2,4,6,8,10,12}, ymin=-0.5, ymax=11, xmin=-0.5, xmax=7.5, xtick={0,1,2,3,4,5,6,7}, ylabel=\empty, yticklabel pos=right, yticklabels=\empty]
\node[fill=white] at (5.5,2) {$^{24}$Mg} ;
\addplot+[very thick, color=black, no marks] table[y=Ex, x=J] {
Ex	     J
0	    0.2
2.31	2
4.52	2
5.205	4
5.46	0.2
5.739	4
7.317	0.2
8.578	2
8.882	4
8.967	1
9.32	2
9.471	3
9.521	4
9.569	2
9.611	1
10.11	0.2
} ; 

\end{groupplot}
\end{tikzpicture}
\caption{\label{fig3} The right panels show the excitation energy spectra of selected nuclei in the upper ZBM space obtained with the REWIL interaction\,\cite{PhysRevC.7.974}, while the left panels display the corresponding experimental data. The $x$ axis represents total angular momentum. Negative-parity states are omitted. }
\end{figure} 

Unlike the single-shell $p$ and $sd$ spaces, the cross-shell model spaces ZBM and ZBM2 provide additional degrees of freedom that can enhance $E0$ transitions. However, their ability to reproduce experimental data also depends on the effective charges and interactions used. Our ZBM-space calculations of $\rho^2(E0)$ are performed for $^{18}$O and for nearby nuclei that are not directly relevant to $\delta_C$ but have large, well-measured $E0$-transition strengths, namely $^{16}$O, $^{20}$Ne, and $^{24}$Mg. The corresponding experimental $\rho^2(E0)\times10^3$ values are 151(18) for $^{16}$O, 430(100) for $^{18}$O, 380(140) for $^{20}$Ne and 380(70) for $^{24}$Mg\,\cite{KIBEDI2022103930}. In addition, we include $^{22}$Ne, which belongs to the same isotriplet as $^{22}$Mg, a $T_z=-1$ superallowed $\beta$-decay emitter, although its $E0$-transition strength is not experimentally known. In the ZBM space, we use four effective interactions, namely REWIL\,\cite{PhysRevC.7.974}, its charge-dependent version\,\cite{OrBr1989x}, ZBMI and ZBMII\,\cite{ZBM1968}, as in the $\delta_C$ calculations in Ref.\,\cite{pwl4-7y27}. With the conventional effective charges ($e_p=1.5$ and $e_n=0.5$), the calculated $\rho^2(E0)$ values for these nuclei substantially underestimate the experimental values for all four interactions, as shown in the upper panel of Fig.\,\ref{fig2}. 
The spread among the four interactions is also large. For $^{18}$O, for example, the calculated $\rho^2(E0)\times10^3$ ranges from about 33 (ZBMI) to 129 (REWILcd), a factor of nearly four, and for $^{22}$Ne from about 14 to 31, a factor of about two. 
We find that the results for $^{16}$O and $^{18}$O obtained with the REWIL and REWILcd interactions can be satisfactorily improved by increasing both $e_p$ and $e_n$ to $e_p\approx3$ and $e_n\approx1$ (this increases $\rho^2(E0)$ by a factor of four in every nucleus), whereas those for the other nuclei, namely $^{20}$Ne, $^{22}$Ne, and $^{24}$Mg, remain far below the measured ones. For $^{22}$Ne, the calculated $\rho^2(E0)$ values are about an order of magnitude smaller than the measured values for the neighboring nuclei $^{20}$Ne and $^{24}$Mg, so they are likely to be underestimated as well. Given the anticorrelation obtained in Sec.\,\ref{deriv}, this raises concerns about the reliability of the $\delta_C$ value for $^{22\text{m}}$Na and $^{22}$Mg. Similar ZBM-space calculations are also performed for the $A=14$ isotriplet. For $^{14}$C, doubling the effective charges raises $\rho^2(E0)\times10^3$ from 4.2--6.9 to 17--28, which still underestimates the measured value of 31(5) for REWIL and REWILcd, but is consistent with it within about one standard deviation for ZBMII. 

In the ZBM2 space, our calculations include $^{38}$Ar and $^{42}$Ca, the $T_z=+1$ members of the $A=38$ and $A=42$ isotriplets, and the neighboring nuclei $^{40}$Ca and $^{44}$Ca, which are not directly relevant to $\delta_C$ but have sizable measured $E0$-transition strengths. The corresponding experimental $\rho^2(E0)\times10^3$ values are 16.1(28) for $^{38}$Ar, 25.9(16) for $^{40}$Ca, 145(14) for $^{42}$Ca and 160(60) for $^{44}$Ca\,\cite{KIBEDI2022103930}. With the same conventional effective charges ($e_p=1.5$ and $e_n=0.5$) and the ZBM2-mod interaction of Ref.\,\cite{Bis2014}, the calculated $\rho^2(E0)$ values also underestimate the experimental data for all four nuclei. As in the ZBM space, the results can be improved by doubling both effective charges, most clearly for $^{42}$Ca. 

Table~\ref{tab1} also shows that $\rho^2(E0)$ is highly sensitive to the size of the model space. In most cases, the values obtained in the $2\hbar\Omega$-truncated space amount to only a few percent to a few tens of percent of those in the full space; for example, about 5\,\% for $^{18}$O (ZBMI and ZBMII), $^{24}$Mg (REWIL) and $^{44}$Ca, and about 13\,\% for $^{42}$Ca. For $^{16}$O with ZBMI and ZBMII, the truncated value even vanishes. The convergence is not monotonic either: for $^{20}$Ne with REWIL and REWILcd, the truncated values are larger than the full-space ones by roughly two orders of magnitude. Given the strong sensitivity and the limit of at most $4\hbar\Omega$ excitations in the ZBM space ($2\hbar\Omega$ for $A=14$), the results are likely not converged, in particular for $^{20}$Ne and $^{24}$Mg, for which the values obtained with the modified effective charges remain much smaller than the experimental ones. 
In contrast, the ZBM2 space allows up to $14\hbar\Omega$ excitations, and for $^{42}$Ca the calculated $\rho^2(E0)$ rises from 4.8 at $2\hbar\Omega$ to 38 in the full space, reaching 152 with the modified effective charges, close to the measured 145(14). 

Fig.\,\ref{fig3} compares the experimental and calculated energy spectra of $^{20}$Ne, $^{22}$Ne, and $^{24}$Mg obtained with the REWIL interaction\,\cite{PhysRevC.7.974}. The calculated spectra for low-lying states, particularly those belonging to the ground-state rotational bands ($0_1^+,2_1^+,4_1^+$), are systematically shifted upward and display larger level spacings than the experimental data. This behavior suggests a weaker deformation, which potentially contributes to the underestimation of the $E0$-transition strengths. The results obtained with other effective interactions, such as ZBMI and ZBMII\,\cite{ZBM1968}, do not show significant improvement either. This failure at the middle-to-upper end of the ZBM space may also reflect insufficient degrees of freedom available in the model space and/or shortcomings of the effective interactions considered. 

Improving the description of $E0$-transition strengths in these nuclei will therefore likely require extended model spaces that include higher $\hbar\omega$ excitations, together with more accurate effective interactions, both of which lie beyond the scope of the present work. Until such improvements are available, the $\delta_C$ values for the corresponding superallowed $0^+\rightarrow0^+$ nuclear $\beta$ decays should be interpreted with the caveats discussed above. 

Although the calculated $\rho^2(E0)$ values lack quantitative agreement with experiment, they show a rough anticorrelation with the SM-WS $\delta_C$ values as a function of mass number $A$ (Fig.\,\ref{fig2}). Since the nucleus-to-nucleus trend of the SM-WS values of $\delta_C$ is supported by CVC\,\cite{HaTo2020}, the systematic underestimate of $\rho^2(E0)$ points to a missing common downward shift in $\delta_C$. If this shift turns out to be nucleus-independent, it could be constrained in the lightest cases, $A=10$ and $A=14$, where reliable \emph{ab initio} calculations of both $\delta_C$ and $\rho^2(E0)$ may become feasible in the near future, and then applied to the heavier cases. Such a downward shift would raise the $\mathcal{F}t$ values and lower $|V_{ud}|$, and the tension with top-row CKM unitarity could then be greater than currently indicated. 

\section{No-core shell-model investigation}\label{NCSM}

To provide an \emph{ab initio} benchmark for the $E0$-transition strength and its correlation with $\delta_C$, we examine the $A=6$ isotriplet within the NCSM framework using three interaction variants. The first is the Daejeon16 (DJ16) interaction\,\cite{SHIROKOV201687}, chosen for its favorable convergence properties and successful description of light nuclei without explicit three-body forces\,\cite{PhysRevC.99.054308,Shin_2017}. 
The other two are chiral N$^3$LO (EMN500) interactions\,\cite{PhysRevC.96.024004} with and without similarity renormalization group (SRG) evolution. For the SRG-evolved interaction, we take the flow parameter to be $\lambda = 2\text{ fm}^{-1}$. 
For computational tractability, explicit three-body forces are omitted in the calculations using the chiral interactions. 
While the effects of three-body forces are not negligible for binding energies and excitation spectra\,\cite{BARRETT2013131}, their omission is expected to have only a small impact on $\delta_C$, since the isospin-nonconserving component of a three-body force is subleading with respect to the isospin-nonconserving terms already included in the two-body part\,\cite{PhysRevC.71.024001}. 
Note also that the Coulomb repulsion constitutes the only source of isospin violation in the calculations employing the DJ16 interaction, since its nuclear component is entirely charge-independent. With the chiral interactions, the charge-dependent terms of the nuclear force contribute as well. 

\begin{figure}
\centering
\input{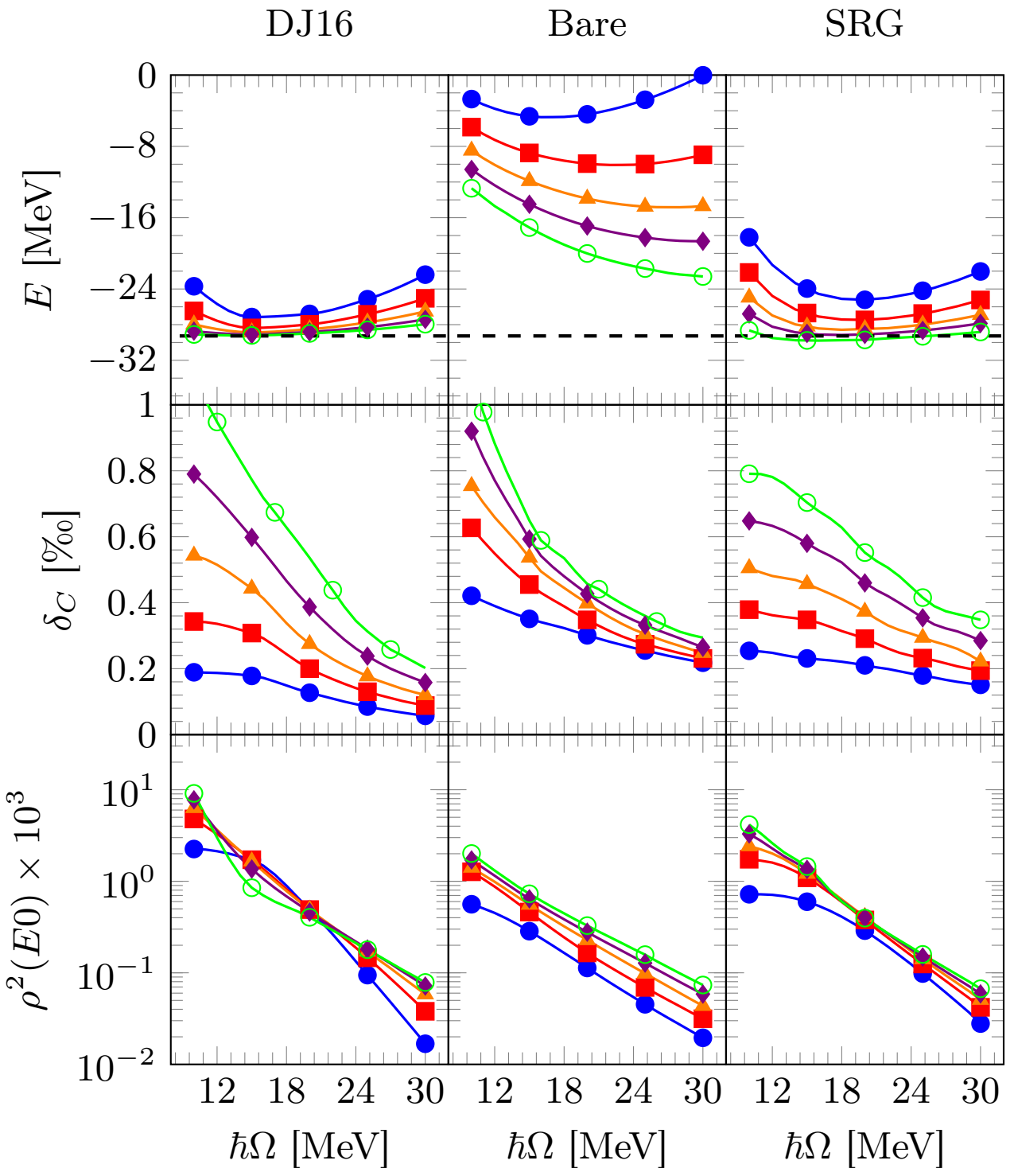}
\caption{\label{fig8} The ground-state energy of $^{6}$He (top row), isospin-symmetry-breaking correction $\delta_C$ for the $^6$Li$\rightarrow ^6$He $\beta$ decay (middle row), and monopole transition strength $\rho^2(E0)$ in $^6$He (bottom row) as functions of $\hbar\Omega$, calculated using the DJ16, bare N3LO (EMN500), and SRG-evolved N$^3$LO (EMN500) interactions (left to right). The dashed horizontal line in the top row indicates the experimental ground-state energy of $^6$He. 
Different marker shapes denote the model spaces with $N_{\max}=4$ (\textcolor{blue}{$\square$}), 6 (\textcolor{red}{$\blacksquare$}), 8 (\textcolor{orange}{$\blacktriangle$}), 10 (\textcolor{violet}{$\blacklozenge$}), and 12 (\textcolor{green}{$\circ$}). Exceptionally, $\delta_C$ is given in {\textperthousand} in the middle-row panels, because its values are very small for this decay.} 
\end{figure}

Our NCSM calculations, including pre- and post-processing steps, are performed using the codes described in Refs.\,\cite{Miyagi2023,johnson2018,johnson2025rhodium}. The evaluation of the $E0$-transition strength is based on the bare $\hat{T}(E0)$ operator with $e_p=e$ and $e_n=0$. The center-of-mass contribution is accounted for by replacing the single-particle $r_i^2$ operator in Eq.\,\eqref{eq1} with $(r_i-R_\text{c.m.})^2$, where $R_\text{c.m.}$ is the center-of-mass position vector. Further details on this correction can be found in Refs.\,\cite{Caprio_2020,j4ky-tn1j}. Center-of-mass contamination in the many-body states is removed by adding a Lawson term to the Hamiltonian\,\cite{GLOECKNER1974313}. 

Since $\delta_C$ and observables associated with $\hat{T}(E0)$ are highly sensitive to the long-range behavior of the nuclear wave functions, converged results are difficult to attain with a harmonic-oscillator basis, even for light systems such as the $A=6$ isotriplet. 
The present investigation therefore relies on sequences of NCSM calculations performed for several values of the oscillator parameter $\hbar\Omega$ in model spaces up to $N_\text{max}=12$. NCSM calculations of $\delta_C$ for the $A=10$ isotriplet, which is not considered here, are discussed in Refs.\,\cite{BARRETT2013131,nocore} and references therein. To the best of our knowledge, no NCSM calculation of an $E0$-transition strength has been reported. 

\begin{figure*}[ht!]
\centering
\input{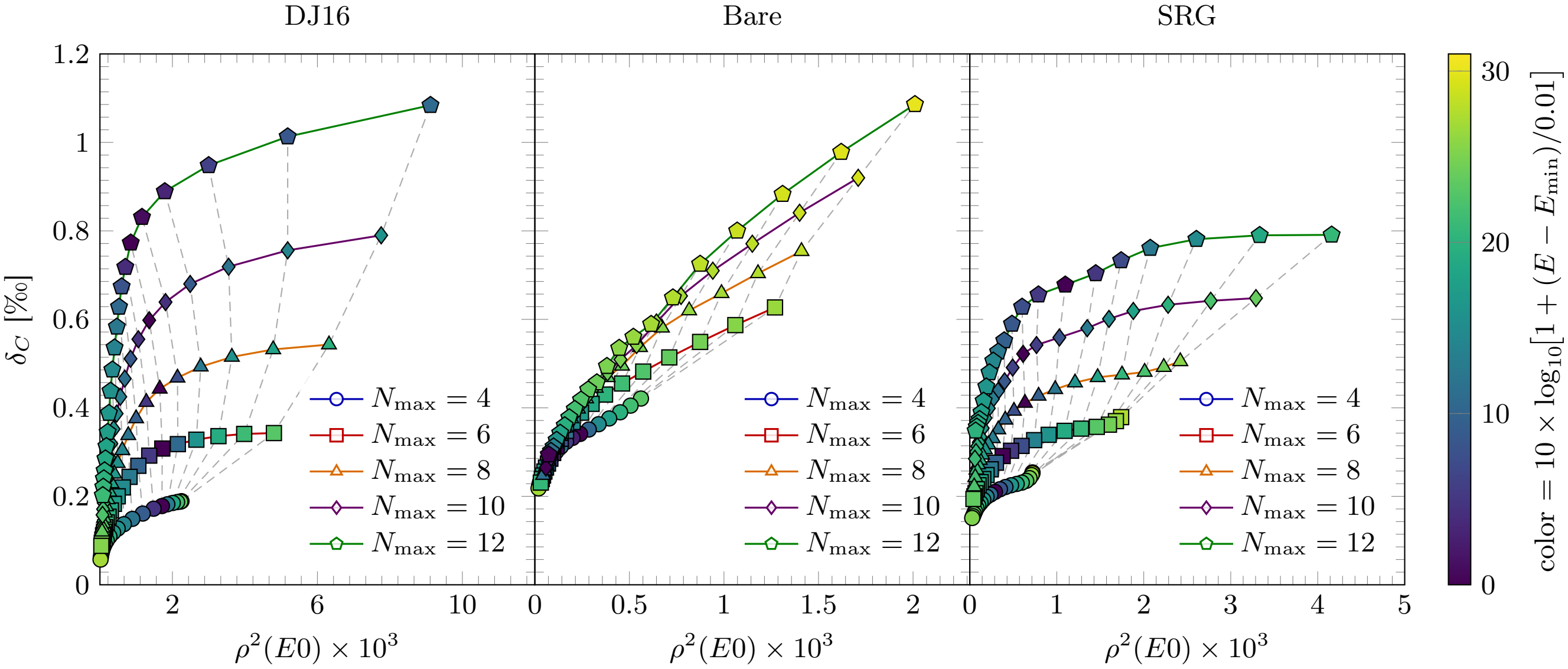}
\caption{\label{fig5} Isospin-symmetry breaking correction $\delta_C$ for the $^6$Li$\rightarrow{}^6$He $\beta$ decay as a function of the monopole transition strength $\rho^2(E0)$ in $^6$He, calculated using the DJ16, bare N$^3$LO (EMN500), and SRG-evolved N$^3$LO (EMN500) interactions. Exceptionally, $\delta_C$ is given in {\textperthousand} on the $y$ axis, because its values are very small for this decay. Each point is a calculation at a given $N_\text{max}$ and $\hbar\Omega$, and dashed curves connect points with the same $\hbar\Omega$. The color shows the ground-state energy of $^6$He above its minimum, $E-E_\text{min}$ (in MeV), on the logarithmic scale $10\times\log_{10}[1+(E-E_\text{min})/0.01]$. At fixed $N_\text{max}$, both $\delta_C$ and $\rho^2(E0)$ decrease with increasing $\hbar\Omega$, as shown in Fig.\,\ref{fig8}.} 
\end{figure*}

The calculated ground-state energies of $^6$He are presented in the top-row panels of Fig.\,\ref{fig8}, which correspond, from left to right, to the DJ16, bare N$^3$LO (EMN500) and SRG-evolved N$^3$LO (EMN500) interactions. The experimental value is indicated by the dashed line in each panel for comparison. With the bare N$^3$LO (EMN500) interaction, the ground-state energies lie well above the experimental value (top middle panel), indicating substantial underbinding. They decrease gradually with increasing $N_\text{max}$ but remain about 5~MeV above the experimental value at $N_\text{max}=12$. In contrast, the DJ16 and SRG-evolved interactions yield better agreement with experiment in the same model spaces. These two interactions exhibit variational minima near $\hbar\Omega\approx15$--20~MeV, where the deviations from experiment are about 1~MeV at $N_\text{max}=12$ (top left and right panels). The calculated $\delta_C$ values for the $^6$Li$\rightarrow{}^6$He decay are shown in the middle-row panels of the same figure. For all three interactions, $\delta_C$ increases systematically with $N_\text{max}$, especially at small $\hbar\Omega$, consistent with previous NCSM studies for the $^{10}$C$\rightarrow{}^{10}$B decay\,\cite{BARRETT2013131,nocore}. This strong $N_\text{max}$ dependence mainly reflects the long-range nature of the Coulomb interaction, the principal source of isospin-symmetry breaking, and renders a conventional extrapolation to larger model spaces impractical. The calculated $\rho^2(E0)$ values for $^6$He are shown in the bottom-row panels of the same figure. In contrast to $\delta_C$, the $\rho^2(E0)$ curves for different $N_\text{max}$ exhibit crossing points as functions of $\hbar\Omega$ close to the variational minima of the ground-state energy, except for the bare N$^3$LO (EMN500) interaction (bottom middle panel). These crossings give a rough, heuristic estimate of the converged value, an approach commonly used for long-range observables in NCSM calculations. From the spread of the crossing points, we obtain a preliminary, conservative range for the $E0$-transition strength of $0.1\lesssim\rho^2(E0)\times10^3\lesssim10$ for $^6$He. 

Because $\delta_C$ and $\rho^2(E0)$ obtained for $^6$He vary differently with $\hbar\Omega$ and $N_\text{max}$, the points on their correlation plot in Fig.\,\ref{fig5} do not follow a consistent trend. This contrasts with the correlation between the electric quadrupole moment and $\braket{R_p^2}^{1/2}$, which emerges robustly even at relatively small $N_\text{max}$, as reported in Refs.\,\cite{frfs-xz86,mxqf-bbp9}. At fixed model space, including $N_\text{max}=12$, $\delta_C$ and $\rho^2(E0)$ are positively correlated, in contrast to the anticorrelation identified in Sec.\,\ref{deriv}. Nevertheless, for the DJ16 interaction (leftmost panel of Fig.\,\ref{fig5}), $\delta_C$ changes steeply over a narrow range of $\rho^2(E0)$ along the energy-minimizing points (the variational optimum in $\hbar\Omega$ at each $N_\text{max}$), tending to form an anticorrelation for $N_\text{max}\geq8$. The SRG-evolved chiral N$^3$LO (EMN500) interaction shows a similar but less clear pattern, and no anticorrelation has emerged yet for $N_\text{max}\le12$. For the bare chiral N$^3$LO (EMN500) interaction, no clear pattern is found, owing to its poorer convergence. Calculations in larger model spaces, which are beyond our current computational resources, and the inclusion of charge-dependent nuclear forces in DJ16 may allow a more robust assessment of this correlation. Both are left for future work. 

\begin{figure}[ht!]
\centering

\pgfplotstableread[col sep=space]{
hw E04 E06 E08 E010 E012 Dr24 Dr26 Dr28 Dr210 Dr212
10 2.25 4.80 6.32 7.76 9.1200 1.13444 1.72029 1.75952 1.67200 1.45774
11 2.22 3.98 4.78 5.18 5.1800 0.91470 1.27065 1.26432 1.18213 1.02409
12 2.13 3.27 3.64 3.55 3.0000 0.72897 0.91558 0.88106 0.80732 0.69435
13 2.01 2.66 2.78 2.49 1.7900 0.57290 0.64693 0.59999 0.53761 0.45980
14 1.86 2.15 2.14 1.81 1.1600 0.44342 0.45345 0.40666 0.35735 0.30553
15 1.71 1.72 1.65 1.36 0.8500 0.33698 0.32248 0.28458 0.24866 0.21472
16 1.48 1.36 1.28 1.06 0.7000 0.24950 0.23137 0.20534 0.18152 0.15992
17 1.18 1.06 0.998 0.844 0.5980 0.17893 0.16318 0.14745 0.13321 0.12046
18 0.894 0.818 0.782 0.685 0.5270 0.12496 0.11378 0.10594 0.09866 0.09195
19 0.660 0.632 0.617 0.562 0.4670 0.08591 0.07938 0.07673 0.07397 0.07110
20 0.490 0.491 0.490 0.461 0.4040 0.05954 0.05659 0.05666 0.05630 0.05549
21 0.363 0.385 0.393 0.379 0.3430 0.04141 0.04112 0.04244 0.04321 0.04343
22 0.263 0.303 0.319 0.315 0.2910 0.02806 0.02982 0.03184 0.03325 0.03404
23 0.188 0.239 0.259 0.262 0.2480 0.01855 0.02161 0.02397 0.02569 0.02679
24 0.133 0.188 0.211 0.219 0.2120 0.01203 0.01566 0.01811 0.01995 0.02120
25 0.0944 0.146 0.171 0.182 0.1790 0.00776 0.01134 0.01374 0.01559 0.01689
26 0.0673 0.113 0.138 0.151 0.1520 0.00486 0.00805 0.01033 0.01212 0.01342
27 0.0478 0.0866 0.112 0.126 0.1286 0.00281 0.00554 0.00763 0.00932 0.01060
28 0.0338 0.0662 0.0899 0.104 0.1085 0.00151 0.00373 0.00560 0.00716 0.00839
29 0.0239 0.0503 0.0724 0.0865 0.0926 0.00078 0.00252 0.00418 0.00558 0.00674
30 0.0168 0.0380 0.0583 0.0718 0.0785 0.00045 0.00180 0.00327 0.00453 0.00559
}\DJdata


\pgfplotstableread[col sep=space]{
hw E04 E06 E08 E010 E012 Dr24 Dr26 Dr28 Dr210 Dr212
10 0.721 1.740 2.420 3.290 4.160 0.460077 0.769182 1.057360 1.159111 1.074434
11 0.720 1.680 2.230 2.770 3.333 0.407389 0.677395 0.884634 0.943793 0.854870
12 0.711 1.600 2.010 2.280 2.605 0.355395 0.579060 0.719545 0.756778 0.690760
13 0.687 1.460 1.750 1.880 2.075 0.305566 0.478062 0.563866 0.597127 0.577845
14 0.649 1.280 1.470 1.600 1.740 0.258491 0.384375 0.432425 0.463407 0.477322
15 0.598 1.090 1.210 1.350 1.448 0.213925 0.300457 0.326990 0.353704 0.380600
16 0.539 0.907 0.982 1.030 1.098 0.174031 0.230582 0.245263 0.265761 0.292077
17 0.475 0.740 0.791 0.767 0.7895 0.139069 0.174916 0.183527 0.197065 0.215532
18 0.410 0.595 0.634 0.613 0.6013 0.109647 0.131740 0.138466 0.144971 0.151254
19 0.347 0.475 0.508 0.493 0.4850 0.085533 0.099326 0.106061 0.106792 0.101518
20 0.289 0.378 0.408 0.400 0.3960 0.066178 0.074999 0.080792 0.080015 0.072668
21 0.237 0.301 0.328 0.325 0.3257 0.050977 0.057002 0.061375 0.061029 0.055963
22 0.193 0.241 0.265 0.266 0.2700 0.039121 0.043543 0.046691 0.046890 0.044140
23 0.155 0.193 0.214 0.219 0.2260 0.029991 0.033493 0.035952 0.036458 0.035011
24 0.124 0.155 0.173 0.181 0.1898 0.022961 0.025905 0.028003 0.028835 0.028403
25 0.0982 0.125 0.141 0.149 0.1590 0.017577 0.020144 0.021863 0.022852 0.023113
26 0.0774 0.101 0.115 0.124 0.1338 0.013447 0.015735 0.017153 0.017878 0.017911
27 0.0608 0.0814 0.0937 0.103 0.1129 0.010280 0.012337 0.013509 0.013922 0.013573
28 0.0475 0.0657 0.0769 0.0857 0.09523 0.007850 0.009700 0.010727 0.010941 0.010344
29 0.0370 0.0531 0.0631 0.0715 0.08032 0.005978 0.007632 0.008735 0.008853 0.007986
30 0.0279 0.0420 0.0508 0.0589 0.0670 0.004556 0.006030 0.007456 0.007579 0.006399
}\SRGdata


\pgfplotstableread[col sep=space]{
hw E04 E06 E08 E010 E012 Dr24 Dr26 Dr28 Dr210 Dr212
10 0.561 1.270 1.410 1.710 2.010 0.29190 0.47806 0.56821 0.52306 0.34260
11 0.506 1.060 1.180 1.400 1.620 0.23550 0.36914 0.44183 0.44980 0.39306
12 0.451 0.874 0.987 1.150 1.310 0.18910 0.28477 0.34583 0.38492 0.40206
13 0.393 0.711 0.816 0.941 1.070 0.15125 0.22005 0.27395 0.32786 0.38178
14 0.337 0.573 0.672 0.773 0.874 0.12062 0.17076 0.21955 0.27801 0.34615
15 0.285 0.461 0.556 0.643 0.730 0.09592 0.13357 0.17846 0.23480 0.30257
16 0.239 0.371 0.461 0.538 0.615 0.07620 0.10542 0.14680 0.19764 0.25796
17 0.199 0.300 0.385 0.453 0.521 0.06058 0.08424 0.12215 0.16597 0.21571
18 0.165 0.244 0.322 0.384 0.446 0.04824 0.06809 0.10253 0.13923 0.17819
19 0.137 0.200 0.271 0.326 0.381 0.03857 0.05573 0.08667 0.11689 0.14640
20 0.113 0.165 0.228 0.278 0.328 0.03095 0.04613 0.07363 0.09845 0.12057
21 0.0936 0.137 0.192 0.237 0.282 0.02498 0.03860 0.06275 0.08332 0.10032
22 0.0777 0.115 0.162 0.203 0.244 0.02026 0.03258 0.05360 0.07085 0.08433
23 0.0648 0.0968 0.137 0.174 0.211 0.01653 0.02772 0.04583 0.06050 0.07175
24 0.0542 0.0818 0.116 0.149 0.182 0.01356 0.02374 0.03922 0.05185 0.06163
25 0.0453 0.0693 0.0985 0.128 0.158 0.01119 0.02043 0.03357 0.04437 0.05284
26 0.0380 0.0589 0.0837 0.109 0.134 0.00927 0.01765 0.02874 0.03781 0.04485
27 0.0321 0.0503 0.0710 0.0931 0.115 0.00772 0.01530 0.02461 0.03215 0.03790
28 0.0272 0.0431 0.0602 0.0795 0.0988 0.00645 0.01328 0.02109 0.02736 0.03210
29 0.0230 0.0368 0.0511 0.0681 0.0851 0.00541 0.01155 0.01808 0.02340 0.02752
30 0.0195 0.0315 0.0436 0.0586 0.0736 0.00456 0.01005 0.01551 0.02022 0.02418
}\BAREdata


\begin{tikzpicture}

\begin{groupplot}[
    group style={
        group size=1 by 1,
        vertical sep=0cm,
        horizontal sep=0cm
    },
    width=\linewidth,
    height=0.95\linewidth,
    xlabel={$|\Delta \braket{R_p^2}|^2$~[fm$^4$]},
    ylabel={$\rho^2(E0)\times10^3$},
    legend style={
        at={(0.03,0.97)},
        anchor=north west,
        draw=none
    },
    legend cell align=left,
    ymax=10,
    ymin=-0.05,
    xmax=2,
    xmin=-0.05,
    minor x tick num=10,
    minor y tick num=8,
]

\nextgroupplot[scaled y ticks=false]


\addplot[color=blue,mark=*,mark repeat=1,very thick]
table[x=Dr24,y=E04] \DJdata;
\addlegendentry{$N_{\max}=4$}

\addplot[color=green,mark=square*,mark repeat=1,very thick]
table[x=Dr26,y=E06] \DJdata;
\addlegendentry{$N_{\max}=6$}

\addplot[color=black,mark=triangle*,mark repeat=1,very thick]
table[x=Dr28,y=E08] \DJdata;
\addlegendentry{$N_{\max}=8$}

\addplot[color=red,mark=diamond*,mark repeat=1,very thick]
table[x=Dr210,y=E010] \DJdata;
\addlegendentry{$N_{\max}=10$}

\addplot[color=orange,mark=o,mark repeat=1,very thick]
table[x=Dr212,y=E012] \DJdata;
\addlegendentry{$N_{\max}=12$}


\addplot[dashed,color=blue,no marks,very thick]
table[x=Dr24,y=E04] \SRGdata;

\addplot[dashed,color=green,no marks,very thick]
table[x=Dr26,y=E06] \SRGdata;

\addplot[dashed,color=black,no marks,very thick]
table[x=Dr28,y=E08] \SRGdata;

\addplot[dashed,color=red,no marks,very thick]
table[x=Dr210,y=E010] \SRGdata;

\addplot[dashed,color=orange,no marks,very thick]
table[x=Dr212,y=E012] \SRGdata;


\addplot[dotted,color=blue,no marks,very thick]
table[x=Dr24,y=E04] \BAREdata;

\addplot[dotted,color=green,no marks,very thick]
table[x=Dr26,y=E06] \BAREdata;

\addplot[dotted,color=black,no marks,very thick]
table[x=Dr28,y=E08] \BAREdata;

\addplot[dotted,color=red,no marks,very thick]
table[x=Dr210,y=E010] \BAREdata;

\addplot[dotted,color=orange,no marks,very thick]
table[x=Dr212,y=E012] \BAREdata;



\end{groupplot}
\end{tikzpicture}
\caption{\label{fig6} $\rho^2(E0)$ in $^6$He as a function of $|\Delta\braket{R_p^2}|^2$ [defined in Eq.\,\eqref{D}], calculated within the no-core shell model. The solid, dashed, and dotted curves represent the results obtained with the DJ16 and chiral N$^3$LO (EMN500) with and without SRG evolution, respectively. Colors and marker shapes distinguish the model spaces with $N_{\max}=4$ (\textcolor{blue}{$\bullet$}), 6 (\textcolor{green}{$\blacksquare$}), 8 (\textcolor{black}{$\blacktriangle$}), 10 (\textcolor{red}{$\blacklozenge$}), and 12 (\textcolor{orange}{$\circ$}), as indicated in the legend.} 
\end{figure}
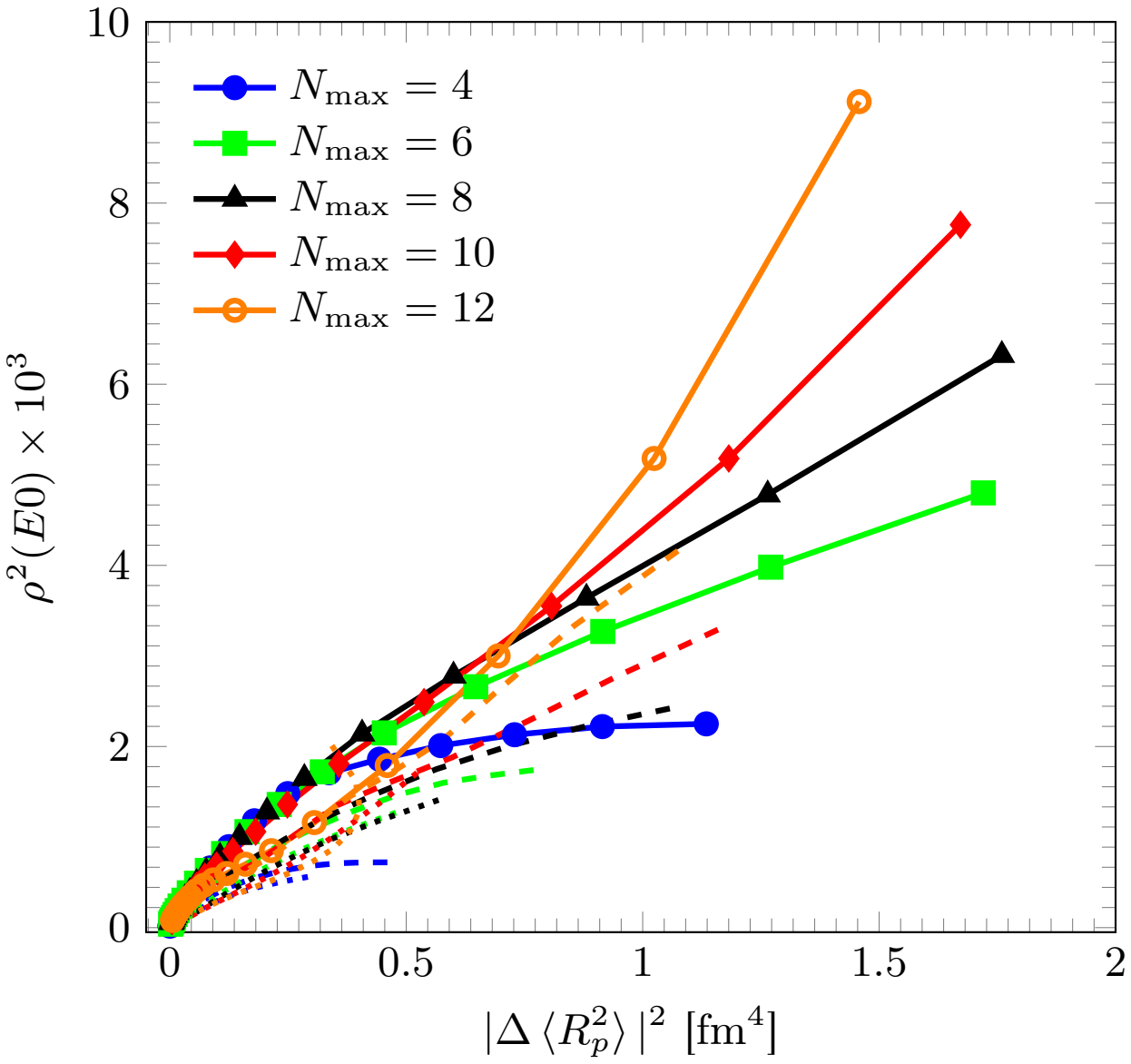 

One additional point of interest concerns the structure of $\rho^2(E0)$. Within the two-state model for shape mixing\,\cite{WOOD1999323}, $\rho^2(E0)$ is proportional to $|\Delta\braket{R_p^2}|^2$, up to a factor that depends on the mixing amplitude, where 
\begin{equation}\label{D}
    \Delta \braket{R_p^2}=\braket{\Psi_f|R_p^2|\Psi_f} - \braket{\Psi_i|R_p^2|\Psi_i}. 
\end{equation}
Here, $\ket{\Psi_i}$ and $\ket{\Psi_f}$ denote the initial and final states before mixing. 
To examine this relationship, we approximate the unmixed states $|\Psi_i\rangle$ and $|\Psi_f\rangle$ by the IAS and the first excited $0^+$ state in the $T_z=+1$ nucleus, respectively. 
Fig.\,\ref{fig6} shows $\rho^2(E0)$ as a function of $|\Delta\braket{R_p^2}|^2$ for $^6$He, as obtained with the three NCSM interactions described above. 
The two quantities show a positive correlation, as expected from the two-state model. However, this correlation depends strongly on the model space and the interaction, although it is more robust than the one between $\delta_C$ and $\rho^2(E0)$ in Fig.\,\ref{fig5}. 
The deviations from a linear dependence seen in the NCSM results are not surprising, since the mixing amplitude is not constant across the calculations and the sensitivity of $\Delta\braket{R_p^2}$ to the long-range part of the nuclear wave functions is not expected to be captured by the two-state picture. 
More importantly, the off-diagonal matrix element of $\hat{T}(E0)$ between the IAS and the third $0^+$ state is stronger than that between the IAS and the second $0^+$ state, which contradicts the two-state assumption. 
The two-state mixing for shapes therefore provides only a rough guide, even for $^6$He, where the corresponding $\rho^2(E0)\times10^3$ values are very small. 

\section{Summary}\label{conc} 

We investigate the correlation between the isospin-symmetry breaking correction, $\delta_C$, to superallowed $0^+\rightarrow0^+$ nuclear $\beta$ decay and the electric monopole transition strength, $\rho^2(E0)$, in the $T_z=+1$ members of isotriplets. 
We perform an analytical study within the two-state mixing framework and find an anticorrelation between these two quantities. In particular, our result suggests that this anticorrelation is more pronounced at small $\rho^2(E0)$. 
Therefore, precise measurements of the electric monopole transition strength may provide a useful probe of $\delta_C$, in particular for the isotriplets with $A=10$ and $14$, for which accurate $\beta$-decay rates are important for constraining weak scalar couplings. 

Benchmark \emph{ab initio} no-core shell-model (NCSM) calculations are also performed for the $A=6$ isotriplet in model spaces up to $N_\text{max}=12$. At the variational minimum, the ground-state energies of $^6$He obtained with the Daejeon16 and SRG-evolved chiral N$^3$LO (EMN500) interactions agree with experiment to within about 1~MeV, whereas the bare chiral N$^3$LO (EMN500) interaction remains underbound by about 5~MeV at $N_\text{max}=12$. 
Our results for $\rho^2(E0)$ in $^6$He are not fully converged. However, those obtained with the Daejeon16 and SRG-evolved chiral N$^3$LO (EMN500) interactions exhibit crossing points among curves for different $N_\text{max}$ as functions of $\hbar\Omega$, providing a preliminary estimate of $0.1\lesssim \rho^2(E0)\times 10^3 \lesssim 10$. 
The convergence of $\delta_C$ is poorer, with no crossing points observed up to $N_\text{max}=12$, mainly reflecting the long-range nature of the Coulomb interaction, the principal driver of isospin-symmetry breaking. Nevertheless, an anticorrelation between $\delta_C$ and $\rho^2(E0)$ tends to emerge along the variational optima for the Daejeon16 interaction, especially for $N_\text{max}\ge8$. NCSM calculations in larger model spaces and with improved interactions, such as Daejeon16 supplemented by nuclear charge-dependent forces, may help further strengthen the present findings. Extending these calculations to heavier isotriplets, such as $A=10$ and 14, for which experimental $\rho^2(E0)$ values are known, would also be an interesting direction for future work. 

The $\delta_C$ values obtained from valence-space shell-model calculations show a rough anticorrelation with the experimental $\rho^2(E0)$ values. However, the corresponding shell-model wave functions tend to underestimate $\rho^2(E0)$ in several cases. To identify the origin of this discrepancy, further investigation of the renormalization of the electric monopole operator in extended valence spaces is needed, as it is currently treated through \emph{ad hoc} effective charges. 
Irrespective of this renormalization ambiguity, the $\delta_C$ values obtained in single-shell model spaces, where $\rho^2(E0)$ vanishes, are likely overestimated, given the anticorrelation derived from the two-state mixing model. 
This applies in particular to the $^{10}\mathrm{C}$ and $^{14}\mathrm{O}$ decays calculated in the $p$-shell model space, as well as to the $^{26}\mathrm{Si}$, $^{26m}\mathrm{Al}$, $^{30}\mathrm{S}$, $^{30m}\mathrm{P}$, $^{34}\mathrm{Ar}$, and $^{34}\mathrm{Cl}$ decays calculated in the $sd$-shell model space, given the sizable experimental $\rho^2(E0)$ values in the corresponding $T_z=+1$ nuclei. 
If these $\delta_C$ values are indeed overestimated, the corrected $\mathcal{F}t$ values for the affected cases would be larger than those obtained in previous shell-model studies, leading to a smaller value of $|V_{ud}|$. The tension with top-row CKM unitarity could therefore be greater than indicated by the Particle Data Group value\,\cite{PhysRevD.110.030001}. 

The present work explores a possible new experimental constraint for $\delta_C$ that could, in principle, be used to benchmark a wide range of theoretical approaches. 
Therefore, more and improved experimental data on electric monopole transitions are a priority for improving tests of the Standard Model. 
In particular, a measurement of the $0_2^+\rightarrow0_1^+$ monopole transition strength in $^{22}$Ne would be especially valuable, as no experimental data are currently available for this nucleus despite the relatively large $\rho^2(E0)$ values observed in neighboring nuclei, where $p-sd$ cross-shell excitations play an important role. 

\begin{acknowledgments} 
This work was supported by the National
Research Foundation of Korea(NRF) grant funded by the Korea government(MSIT)(No. RS-2024-00457037), Postdocs(LAMP) Program of the National Research Foundation of Korea(NRF) grant funded by the Ministry of Education(No.  RS-2024-00442483), and by the Yonsei University Research Fund of 2025-22-0040. N.~A.~Smirnova acknowledges the financial support of CNRS/IN2P3, France, via ABI-CONFI Master project. The work of Y.-H. Song was supported by the Rare Isotope Science Project of Institute for Basic Science(IBS-I001-01);  National Research Foundation of Korea(NRF) funded by Ministry of Science and ICT(2013M7A1A1075764,RS-2024-00436392); J. Ha was supported by the Institute for Basic Science (IBS-R031-Y3); Computational resources were provided by the National Supercomputing Center of Korea with supercomputing resources 
including technical support (KSC-2024-CRE-0256). This material is based upon work (C. Johnson) supported by the U.S. Department of Energy, Office of Science, Office of Nuclear Physics, 
under Award Number  DE-FG02-03ER41272.

\end{acknowledgments} 

\bibliography{ref} 

\appendix 

\section{Key Commutator Relations}\label{ss} 

According to the isospin decomposition of $\hat{T}(E0)$ given in Eqs.\,\eqref{eq2x} and \eqref{eq2}, the commutator between the Fermi and $E0$ transition operators can be broken as 
\begin{equation}\label{a1}
    [\hat{T}(E0),F_\pm]=[\hat{T}^{(0)}(E0),F_\pm]+[\hat{T}^{(1)}(E0),F_\pm], 
\end{equation}
where the first term on the right-hand side vanishes, i.e., $[\hat{T}^{(0)}(E0),F_\pm]=0$, while the second term can be evaluated using the SU(2) isospin algebra\footnote{We employ the identities, $[t_{zi},t_i^\pm]=\pm t_i^\pm$ and $[t_i^\mp,t_i^\pm]=\mp2t_{zi}$.} as 
\begin{equation}\label{a2}
\begin{array}{ll}
[\hat{T}^{(1)}(E0),F_\pm]&\displaystyle= 2e^{(1)}\sum_{i=1}^A[t_{zi},t_i^\pm]r_i^2 \\ 
&\displaystyle=\pm2e^{(1)}\sum_{i=1}^At_i^\pm r_i^2=\pm e^{(1)}Q^{(1)}_{\pm1}. 
\end{array}
\end{equation} 
Here, $Q^{(1)}_{\pm1}=2\sum_{i=1}^At_i^\pm r_i^2$ corresponding to the monopole operator employed in Ref.\,\cite{AUERBACH2022122521}. Using this result, it is straightforward to evaluate the double commutator 
\begin{equation}\label{a3}
\begin{array}{ll}
    [F_\mp,[\hat{T}(E0),F_\pm]]&\displaystyle=[F_\mp,[\hat{T}^{(1)}(E0),F_\pm]] \\
    &\displaystyle=\pm e^{(1)}[F_\mp,Q^{(1)}_{\pm1}] \\
    &\displaystyle=\pm 2e^{(1)}\sum_{i=1}^A[t_i^\mp,t_i^\pm]r_i^2 \\
    &\displaystyle
    =-2\hat{T}^{(1)}(E0). 
\end{array}
\end{equation} 
Writing the left-hand side of Eq.\,\eqref{a3} explicitly, one arrives at 
\begin{equation}\label{a4}
\begin{array}{ll} 
-2\hat{T}^{(1)}(E0) &\displaystyle= F_\mp \hat{T}(E0)F_\pm - F_\mp F_\pm \hat{T}(E0) \\[0.1in] 
&\displaystyle- \hat{T}(E0)F_\pm F_\mp + F_\pm \hat{T}(E0)F_\mp . 
\end{array}
\end{equation} 

The diagonal matrix element of Eq.\,\eqref{a4} between a many-particle state $\ket{a}$ can be expressed as 
\begin{equation}\label{a6}
\begin{array}{ll} 
-2\braket{a|\hat{T}^{(1)}(E0)|a} &\displaystyle=\sum_{bb'}\braket{a|F_\mp|b}\braket{b|\hat{T}(E0)|b'}\braket{b'|F_\pm|a} \\
&\displaystyle-\sum_{ba'} \braket{a|F_\mp|b}\braket{b|F_\pm|a'}\braket{a'|\hat{T}(E0)|a} \\
&\displaystyle- \sum_{ca'} \braket{a|\hat{T}(E0)|a'}\braket{a'|F_\pm|c} \braket{c|F_\mp|a} \\
&\displaystyle+ \sum_{cc'} \braket{a|F_\pm|c'} \braket{c'|\hat{T}(E0)|c} \braket{c|F_\mp|a} , 
\end{array}
\end{equation} 
where $\ket{b}$, $\ket{b'}$, $\ket{a'}$, $\ket{c}$, and $\ket{c'}$ are intermediate states determined by the selection rules of Fermi and $E0$ transitions. 

\section{Isospin-Symmetry Limit}\label{s0}

In the limit of exact isospin symmetry ($H\to H_0$, so that the angle brackets
in Eq.\,\eqref{a6} become round), the Fermi matrix elements are nonvanishing only when the initial and final states are isobaric analog states. In this case, Eq.\,\eqref{a6} reduces to 
\begin{equation}\label{a7}
\begin{array}{ll} 
-2(a|\hat{T}^{(1)}(E0)|a) &\displaystyle=(a|F_\mp|b)(b|\hat{T}(E0)|b)(b|F_\pm|a) \\[0.1in]
&\displaystyle-(a|F_\mp|b)(b|F_\pm|a)(a|\hat{T}(E0)|a) \\[0.1in]
&\displaystyle- (a|\hat{T}(E0)|a)(a|F_\pm|c) (c|F_\mp|a) \\[0.1in]
&\displaystyle+ (a|F_\pm|c) (c|\hat{T}(E0)|c) (c|F_\mp|a) , 
\end{array} 
\end{equation} 
where $|b)$ and $|c)$ are the isobaric analog states of $|a)$ with isospin projections $T_{zb}=T_{za}\pm1$ and $T_{zc}=T_{za}\mp1$, respectively. Eq.\,\eqref{a7} can then be written as 
\begin{equation}\label{a8}
\begin{array}{ll} 
-2(a|\hat{T}^{(1)}(E0)|a) &\displaystyle=|\mathcal{F}_{11}^{ab\pm}|^2 \left[ (b|\hat{T}(E0)|b)-(a|\hat{T}(E0)|a) \right] \\[0.1in]
&\displaystyle+ |\mathcal{F}_{11}^{ac\mp}|^2 \left[ (c|\hat{T}(E0)|c) - (a|\hat{T}(E0)|a) \right] , 
\end{array} 
\end{equation} 
where $\mathcal{F}_{11}^{ab\pm}=(b|F_\pm|a)$ and $\mathcal{F}_{11}^{ac\mp}=(c|F_\mp|a)$. For a spinless isotriplet, one has $|\mathcal{F}_{11}^{ab\pm}|^2=|\mathcal{F}_{11}^{ac\mp}|^2=2$ whenever the analog state exists, and 0 otherwise. Here, the subscripts $11$ denote that both the initial (first index) and final (second index) states are the lowest states for the corresponding angular momentum and parity. 
Eq.\,\eqref{a8} can be rewritten in terms of reduced matrix elements in isospin space by means of the Wigner-Eckart theorem. Defining $\mathcal{R}_x=(x||\hat{T}^{(1)}(E0)||x)/(a||\hat{T}^{(1)}(E0)||a)$ for $x=a,b,c$, one has
\begin{equation}\label{a8x}
\begin{array}{ll} 
-2C^{T1T}_{T_{za}0T_{za}} &\displaystyle=|\mathcal{F}_{11}^{ab\pm}|^2\left( \mathcal{R}_b C^{T1T}_{T_{zb}0T_{zb}}-C^{T1T}_{T_{za}0T_{za}} \right) \\[0.1in]
&\displaystyle+|\mathcal{F}_{11}^{ac\mp}|^2 \left( \mathcal{R}_c C^{T1T}_{T_{zc}0T_{zc}} - C^{T1T}_{T_{za}0T_{za}} \right), 
\end{array} 
\end{equation} 
where $C^{T_1T_2T_3}_{T_{z1}T_{z2}T_{z3}}=\braket{T_1T_{z1};T_2T_{z2}|T_3T_{z3}}$ is the isospin Clebsch--Gordan coefficient. 
Note that all isoscalar contributions on the right-hand side of Eq.\,\eqref{a8x} cancel exactly. Furthermore, $\mathcal{R}_b=\mathcal{R}_c=1$, since $|a)$, $|b)$, and $|c)$ belong to the same isobaric multiplet. Consequently, Eq.\,\eqref{a8x} reduces to the model-independent expression  
\begin{equation}\label{a9}
\begin{array}{ll} 
-2C^{T1T}_{T_{za}0T_{za}} &\displaystyle=|\mathcal{F}_{11}^{ab\pm}|^2\left( C^{T1T}_{T_{zb}0T_{zb}} -C^{T1T}_{T_{za}0T_{za}} \right) \\[0.1in]
&\displaystyle + |\mathcal{F}_{11}^{ac\mp}|^2\left( C^{T1T}_{T_{zc}0T_{zc}} - C^{T1T}_{T_{za}0T_{za}} \right) . 
\end{array} 
\end{equation} 
This result suggests that the excited-state contributions to Eq.\,\eqref{a6}, and hence the connection between Fermi and $E0$ transitions, arise entirely from isospin mixing. Consequently, the experimental $E0$-transition strength could provide a sensitive probe of isospin-symmetry breaking effects. 

\section{Fermi Matrix Elements in the Two-State Mixing Approximation}\label{F1} 

Within the two-level mixing framework, the perturbed states, i.e., eigenstates
of $H$, are expressed in terms of eigenstates of $H_0$ (round brackets, good
isospin) as 
\begin{align}
\ket{0_1^+,\xi}&\displaystyle=\sqrt{1-\alpha_\xi^2}|0_1^+,\xi) + \alpha_\xi|0_2^+,\xi), \\[0.1in]
\ket{0_2^+,\xi}&\displaystyle=-\alpha_\xi|0_1^+,\xi) + \sqrt{1-\alpha_\xi^2}|0_2^+,\xi), 
\end{align} 
where $\alpha_\xi$ is given by Eq.\,\eqref{alpha1} with $\Psi_\text{IAS}=0_1^+$
and $\Psi=0_2^+$ in nucleus $\xi$, and is taken to be real. Recall that $|0_1^+,a)$, $|0_1^+,b)$, and $|0_1^+,c)$ are isobaric analog states. For brevity, their common isospin quantum number is omitted, and an isotriplet is assumed, with the members ordered such that $F_+$ connects $b\to c\to a$ (note that $b$ here is thus distinct from the $T_z=2$ nucleus $b$ of Appendix\,\ref{s2}, which does not belong to the isotriplet). Consequently, the only non-vanishing unperturbed Fermi matrix elements
$\mathcal{F}^{xy+}_{\pi\chi}=(0^+_\chi,y|F_+|0^+_\pi,x)$ (upper indices: initial and final nucleus; lower indices: initial and final $0^+$ state; see
Appendix\,\ref{s0}) are $\mathcal{F}^{bc+}_{11}$ and
$\mathcal{F}^{ca+}_{11}$, whereas for nonanalog transitions, $\mathcal{F}^{bc+}_{12}=\mathcal{F}^{bc+}_{21}=\mathcal{F}^{bc+}_{22}=0$ and $\mathcal{F}^{ca+}_{12}=\mathcal{F}^{ca+}_{21}=\mathcal{F}^{ca+}_{22}=0$. 

Based on these properties, Fermi matrix elements between admixed states, $F^{xy+}_{\pi\chi}=\braket{0^+_\chi,y|F_+|0^+_\pi,x}$, can be evaluated straightforwardly. The matrix elements between the lower admixed
states are 
\begin{align}
    F^{ca+}_{11} &\displaystyle=\mathcal{F}^{ca+}_{11}\sqrt{(1-\alpha_c^2)(1-\alpha_a^2)}, \\[0.1in]
    F^{bc+}_{11} &\displaystyle=\mathcal{F}^{bc+}_{11}\sqrt{(1-\alpha_b^2)(1-\alpha_c^2)}. 
\end{align} 
Squaring these expressions and expanding to leading order in the mixing amplitudes gives  
\begin{align}\label{def}
    (F^{ca+}_{11})^2 &\displaystyle=|\mathcal{F}^{ca+}_{11}|^2(1-\alpha_a^2-\alpha_c^2) + \mathcal{O}(\alpha^4),\\[0.1in] 
    (F^{bc+}_{11})^2 &\displaystyle=|\mathcal{F}^{bc+}_{11}|^2(1-\alpha_c^2-\alpha_b^2) + \mathcal{O}(\alpha^4). 
\end{align} 

For the Fermi matrix elements between the upper admixed states, we obtain 
\begin{align}
F^{ca+}_{22}&\displaystyle=\mathcal{F}^{ca+}_{11}\alpha_c\alpha_a, \\[0.1in] 
F^{bc+}_{22}&\displaystyle=\mathcal{F}^{bc+}_{11}\alpha_b\alpha_c. 
\end{align}

The off-diagonal Fermi matrix elements can be evaluated similarly, 
\begin{align}
F^{ca+}_{12}&\displaystyle=-\mathcal{F}^{ca+}_{11}\alpha_a\sqrt{1-\alpha_c^2}, \\[0.1in]
F^{bc+}_{12}&\displaystyle=-\mathcal{F}^{bc+}_{11}\alpha_c\sqrt{1-\alpha_b^2},
\end{align}
which yields   
\begin{align}
(F^{ca+}_{12})^2&\displaystyle=|\mathcal{F}^{ca+}_{11}|^2\alpha_a^2(1-\alpha_c^2)=|\mathcal{F}^{ca+}_{11}|^2\alpha_a^2 + \mathcal{O}(\alpha^4), \\[0.1in]
(F^{bc+}_{12})^2&\displaystyle=|\mathcal{F}^{bc+}_{11}|^2\alpha_c^2(1-\alpha_b^2)=|\mathcal{F}^{bc+}_{11}|^2\alpha_c^2 + \mathcal{O}(\alpha^4).
\end{align}
Similarly, the other off-diagonal matrix elements are 
\begin{align}
F^{ca+}_{21}&\displaystyle=-\mathcal{F}^{ca+}_{11}\alpha_c\sqrt{1-\alpha_a^2}, \\[0.1in]
F^{bc+}_{21}&\displaystyle=-\mathcal{F}^{bc+}_{11}\alpha_b\sqrt{1-\alpha_c^2},
\end{align}
so that 
\begin{align}
(F^{ca+}_{21})^2&\displaystyle= |\mathcal{F}^{ca+}_{11}|^2\alpha_c^2 + \mathcal{O}(\alpha^4), \\[0.1in]
(F^{bc+}_{21})^2&\displaystyle= |\mathcal{F}^{bc+}_{11}|^2\alpha_b^2 + \mathcal{O}(\alpha^4). 
\end{align}
Thus, $(F^{ca+}_{12})^2 \approx (F^{ca+}_{21})^2$ and $(F^{bc+}_{12})^2 \approx (F^{bc+}_{21})^2$ when the mixing amplitudes in the parent and daughter nuclei are comparable, i.e., when $\alpha_a^2 \approx \alpha_c^2 \approx\alpha_b^2$. 

\section{Relation Between $E0$ and Fermi Matrix Elements Within the Two-State Mixing Approximation}\label{s2}

For compactness, the general expression in Eq.\,\eqref{a6} may be rewritten as 
\begin{equation}\label{dd}
-2V^{aa}_{11}=\sum_{\pi\chi}\left( A_{\pi\chi}^{\{a,b\}} + B_{\pi\chi}^{\{a,c\}} \right) , 
\end{equation} 
where
\begin{align}
A_{\pi\chi}^{\{a,b\}}&=F^{ba-}_{\pi1}(T^{bb}_{\chi\pi}F^{ab+}_{1\chi} - F^{ab+}_{\chi\pi}T^{aa}_{1\chi}), \\
B_{\pi\chi}^{\{a,c\}}&=F^{ac-}_{1\pi}(-T^{aa}_{\chi1}F^{ca+}_{\pi\chi} + F^{ca+}_{\chi1}T^{cc}_{\pi\chi}), 
\end{align}
with $T_{\pi\chi}^{ab}=\braket{0_\chi^+,b|\hat{T}(E0)|0_\pi^+,a}$, and $F^{xy\pm}_{\pi\chi}$ being the admixed Fermi matrix elements of
Appendix\,\ref{F1}. The isoscalar and isovector components of $T_{\pi\chi}^{ab}$ are denoted by $S_{\pi\chi}^{ab}$ and $V_{\pi\chi}^{ab}$, respectively. Since $\hat{T}(E0)$ is a Hermitian operator and the wave functions can be taken real, $T^{\xi\xi}_{12}=T^{\xi\xi}_{21}$. Likewise, since $F_-=F_+^\dagger$, $F^{ac-}_{ij}=F^{ca+}_{ji}$. We are interested in the situation where $T_{za}=1$, $T_{zc}=0$, and $T_{zb}=2$ so that $F_+$ connects $c\to a\to b$ (this $b$ is unrelated to the $T_z=-1$ member $b$ of Appendix~\ref{F1}), for which $A_{\pi\chi}^{\{a,b\}}$ is entirely isospin forbidden (a nucleus with $T_z=2$ has $T\geq2$ and therefore contains no $T=1$ states) and is expected to be negligibly small, as states with $J^\pi=0^+,T=2$ are largely separated in energy from the isobaric analog states. The remaining terms, $B_{\pi\chi}^{\{a,c\}}$, are partially isospin forbidden, except for the lowest $0^+$ states in nuclei $a$ and $c$, where the Fermi strength is entirely exhausted if isospin is conserved\footnote{The nuclei $a$ and $c$ correspond to the neutron-rich and self-conjugate members of the isotriplet, respectively.}. 

Because of Eq.\,\eqref{alpha1}, the mixing amplitude is inversely proportional
to the energy separation, so a two-state truncation of the sums in Eq.\,\eqref{dd} should provide a reasonable approximation, sufficient for a qualitative correlation study. Retaining only the lowest $0^+$ states (the isobaric analog states) and the next excited $0^+$ states in both nuclei $a$ and $c$, so that $\pi,\chi=1,2$, and neglecting $A_{\pi\chi}^{\{a,b\}}$, squaring Eq.\,\eqref{dd} gives 
\begin{equation}\label{ff}
\Big(\sum_{\pi,\chi=1}^{2}B_{\pi\chi}^{\{a,c\}}\Big)^2=4\left(V^{aa}_{11}\right)^2. 
\end{equation}

Using the two-state expressions derived in Appendix\,\ref{F1}, with $|\mathcal{F}^{ca+}_{11}|^2=2$, we obtain, up to second order in mixing amplitudes, 
\begin{align}
B_{11}^{\{a,c\}}&=2(1-\alpha_a^2-\alpha_c^2)(T_{11}^{cc}-T_{11}^{aa}), \\
B_{12}^{\{a,c\}}&=2(\alpha_a T_{21}^{aa} - \alpha_c T_{12}^{cc}), \\
B_{21}^{\{a,c\}}&=-2\alpha_c(\alpha_c T_{11}^{aa}+T_{21}^{cc}), \\
B_{22}^{\{a,c\}}&=2\alpha_c^2 T_{22}^{cc}. 
\end{align} 
For simplicity, we assume that $|\alpha_a| \approx |\alpha_c|$, so that $\alpha_c \approx \phi\alpha_a$, where $\phi=\pm1$. We define $\alpha\equiv\alpha_a$. Substituting these relations into Eq.\,\eqref{ff}, we obtain 
\begin{widetext}
\begin{align}\label{u2}
&\alpha^2\Big[ (T_{21}^{aa})^2
-4\phi T_{21}^{aa}T_{21}^{cc}
+4(T_{21}^{cc})^2 + 2(T_{11}^{cc}-T_{11}^{aa})
(T_{22}^{cc}-T_{11}^{aa}) - 4(T_{11}^{cc}-T_{11}^{aa})^2
\Big] \nonumber\\
&+\alpha\Big[
2(T_{11}^{cc}-T_{11}^{aa})
(T_{21}^{aa}-2\phi T_{21}^{cc})
\Big] - \big[(V_{11}^{aa})^2
-(T_{11}^{cc}-T_{11}^{aa})^2\big]=0.
\end{align}
\end{widetext} 
The roots are 
\begin{widetext}
\begin{align}\label{uroots}
\alpha_\pm=
\frac{
-(T_{11}^{cc}-T_{11}^{aa}) (T_{21}^{aa}-2\phi T_{21}^{cc} ) \pm \sqrt{\Delta}
}{
(T_{21}^{aa})^2
-4\phi T_{21}^{aa}T_{21}^{cc}
+4(T_{21}^{cc})^2+2(T_{11}^{cc}-T_{11}^{aa})
(T_{22}^{cc}-T_{11}^{aa})-4(T_{11}^{cc}-T_{11}^{aa})^2
}, 
\end{align}
where the discriminant is given by
\begin{align}
\Delta & =(T_{11}^{cc}-T_{11}^{aa})^2 (T_{21}^{aa}-2\phi T_{21}^{cc} )^2 \\ \nonumber
& - \Big[ 
(T_{21}^{aa})^2
-4\phi T_{21}^{aa}T_{21}^{cc}
+4(T_{21}^{cc})^2 
+2(T_{11}^{cc}-T_{11}^{aa})
(T_{22}^{cc}-T_{11}^{aa})
-4(T_{11}^{cc}-T_{11}^{aa})^2
\Big] \\ \nonumber
& \times \Big[
(T_{11}^{cc}-T_{11}^{aa})^2
-(V_{11}^{aa})^2 \Big].
\end{align}
\end{widetext}
Real roots require $\Delta\ge0$. Within this restricted isospin-mixing model, the isospin-symmetry-breaking correction is approximately $\delta_C\approx2\alpha^2$. 

\end{document}